\documentclass[aps]{revtex4-2}

\usepackage{amsmath}
\usepackage{amssymb}
\usepackage{exscale}
\numberwithin{equation}{section}
\usepackage{graphicx}
\usepackage{float}
\usepackage[colorlinks=true,linkcolor=blue,citecolor=blue,urlcolor=blue]{hyperref}

\newcommand{\EE}{ {\bf E}}
\newcommand{\BB}{ {\bf B}}

\begin{document}
\title{Dark-Photon-Induced Electromagnetic Fields by a Conducting Spherical Shell}
\author{Xin Qi}
\email[]{qixin2@stu.scu.edu.cn}
\affiliation{Institute for Particle and Nuclear Physics, College of Physics, Sichuan University, Chengdu  610065, P.~R.~China}

\author{Yipeng Xie}
\email[]{xieyipeng24@csu.ac.cn}
\affiliation{Technology and Engineering Center for Space Utilization, Chinese Academy of Sciences, 9th Building, Dengzhuang Road, Haidian District, Beijing, 100094,P. R. China}

\author{Meng Shi}
\email[]{shimeng@csu.ac.cn}
\affiliation{Technology and Engineering Center for Space Utilization, Chinese Academy of Sciences, 9th Building, Dengzhuang Road, Haidian District, Beijing, 100094,P. R. China}

\author{Zhiguang Xiao}
\email[]{xiaozg@scu.edu.cn, Corresponding author}
\affiliation{Institute for Particle and Nuclear Physics, College of Physics, Sichuan University, Chengdu  610065, P.~R.~China}

\author{Han-Qing Zheng}
\email[]{zhenghq@scu.edu.cn}
\affiliation{Institute for Particle and Nuclear Physics, College of Physics, Sichuan University, Chengdu  610065, P.~R.~China}

\author{Jinmian Li}
\email[]{jmli@scu.edu.cn}
\affiliation{Institute for Particle and Nuclear Physics, College of Physics, Sichuan University, Chengdu  610065, P.~R.~China}

\date{\today}

\begin{abstract}
  We study the ordinary electromagnetic field induced by dark-photon dark matter in a closed conducting spherical shell in the mass-eigenfield formalism. Unlike the usual treatment of dish antennas, which starts from a local planar approximation, the full spherical boundary conditions are retained in solving for the electromagnetic fields of the cavity system. In the perfect-conductor limit, the current density and electric field inside the conducting shell, induced by a dark-photon field of fixed polarization, are found to be nonzero. Only the $l=1, m=0$ spherical-harmonic mode is excited.
To model the detector inside the cavity, an absorbing boundary condition is imposed at a finite radius.
      For fixed frequency and dark-photon field amplitude, the absorbed power per unit shell area is maximal at $k_0R=\sqrt{2}$, where $k_0$ is the free-space microwave wave number, whereas the total absorbed power increases monotonically with the shell radius. In the high-frequency limit, the total power scales with the shell area and is independent of frequency.
      To study the resonant modes of a hollow spherical cavity, a shell with finite conductivity and finite thickness is also considered. For a fixed cavity radius, the central electric-field amplitude at the resonant frequency increases modestly with the order of the resonant mode.
      This property may make Rydberg-atom-based detectors, which directly measure electric field strength rather than power, advantageous for detecting higher-mass dark photons.
\end{abstract}

\maketitle
\section{Introduction}

In recent years, dark-matter candidates with masses below the meV scale have attracted considerable attention, and the dark photon is among the most promising. The dark photon is a vector boson associated with an additional \(U(1)'\) gauge field that can appear in various models beyond the Standard Model. It couples to Standard-Model particles only through very weak kinetic mixing with the ordinary photon~\cite{Fayet:1980rr,Okun:1982xi,Holdom1986,foot:1991kb,foot:1991bp,Fabbrichesi2020,Caputo2021}. In this mass regime, if dark photons constitute nonrelativistic dark matter, their large phase-space occupation number allows them to be approximated, on laboratory scales, by a coherent classical oscillating field. Dark-photon dark matter may be produced by quantum fluctuations during inflation~\cite{Graham:2015rva} or through a coupling between the dark photon and the inflaton~\cite{Nakai:2020cfw}. Other proposed mechanisms include misalignment of the dark-photon field~\cite{Nelson:2011sf,Arias2012} and tachyonic amplification of dark-photon modes by a coherently oscillating axion field~\cite{Agrawal:2018vin}. We focus on sub-meV dark photons with masses above 10 $\mu$eV, for which the induced electromagnetic field oscillates at microwave frequencies.

Laboratory searches for dark-photon dark matter in this wavelike mass regime are dominated by two classes of devices: resonant cavity haloscopes and broadband dish antennas. The haloscope was originally devised for axion detection~\cite{Sikivie1983}, in which a microwave cavity is tuned to the dark-matter frequency so that the converted signal is resonantly enhanced by the cavity quality factor; the signal power
is proportional to the product of  the mode volume $V$, a form factor $C$ and the cavity quality factor if the cavity quality factor is much smaller than the dark matter quality factor~\cite{Sikivie:1985yu,Krauss:1985ub,Arias2012,Cervantes2024SRF}.
Because the same instrument is also sensitive to dark photons, existing axion-haloscope data have been recast into competitive dark-photon limits~\cite{Ghosh2021}. However, the haloscope approach encounters a serious difficulty at high dark-photon masses. Resonance requires a cavity mode to coincide with the dark-photon frequency, so the cavity dimensions must remain of the order of a microwave wavelength; above roughly 50~$\mu$eV (\(\gtrsim 12\)~GHz), the fundamental-mode cavity becomes very small, and since the generated microwave power scales with the mode volume, the signal power drops sharply. The quality factor also tends to degrade at such frequencies~\cite{Cervantes2022Orpheus,Wei2025USTC}. Various remedies have been attempted, including dielectric-based resonators and haloscopes~\cite{JaeckelRedondo2013Resonant,Cervantes2022Orpheus,Wei2025USTC,Chiles2022,MADMAX2025DP}, superconducting radio-frequency cavities with quality factors of order \(10^{10}\)~\cite{Cervantes2024SRF,Tang2024SHANHE}, and cryogenic millimeter-wave receivers~\cite{Kotaka2023}.

To overcome this volume penalty, the dish-antenna scheme was proposed~\cite{Horns2013,JaeckelRedondo2013Antenna}. In the planar-conductor approximation, the effective electric field induced by the dark photon drives oscillations of the free electrons in the conductor; the resulting ordinary electromagnetic radiation is emitted from the conducting surface predominantly in the direction of the local surface normal~\cite{Horns2013,JaeckelRedondo2013Resonant}. A spherical dish reflector then focuses this radiation onto a detector placed at the focal point. The decisive advantage of the dish antenna is that the collected microwave power is proportional to the collecting area of the reflector rather than to a volume and is independent of frequency~\cite{JaeckelRedondo2013Resonant,Ramanathan2023}; the scheme can therefore be scaled to very large apertures, and even existing radio telescopes have been proposed as instruments for dark-photon searches~\cite{An2023RadioTelescopes}. Moreover, since no resonant cavity is involved, a dish-antenna search is inherently broadband.

Experiments in both families are now active. Haloscope-type searches include the ADMX-Orpheus experiment at 65.5--69.3~$\mu$eV~\cite{Cervantes2022Orpheus}, the recasting of existing axion-haloscope data covering 1--30~$\mu$eV~\cite{Ghosh2021}, superconducting radio-frequency cavity searches at 5.35~$\mu$eV~\cite{Cervantes2024SRF} and around 1.3~GHz~\cite{Tang2024SHANHE}, a millimeter-wave dielectric haloscope at 388--391~$\mu$eV~\cite{Wei2025USTC}, and an optical multilayer dielectric haloscope at 0.7--0.8~eV~\cite{Chiles2022}; the MADMAX prototype has pushed the exclusion limit on the kinetic mixing parameter near \(m_X\simeq 80\,\mu{\rm eV}\) to the level of \(\chi\simeq 1.1\times10^{-13}\)~\cite{MADMAX2025DP}. Dish-antenna-type searches include the Tokyo dish-antenna experiment at 3.1~eV~\cite{Suzuki2015}, SHUKET at 21--28~$\mu$eV~\cite{SHUKET2019}, FUNK in the visible and near-ultraviolet range~\cite{FUNK2020}, a plane-parabolic mirror search in the meV range~\cite{Knirck2018}, DOSUE-RR at 41--74~$\mu$eV~\cite{DOSUERR2024}, a cryogenic millimeter-wave receiver at 74--110~$\mu$eV~\cite{Kotaka2023}, the BREAD coaxial dish antenna at 44--52~$\mu$eV~\cite{BREAD2024}, and the QUALIPHIDE experiment at 20--30~$\mu$eV, in which a metallic dish feeds a horn antenna~\cite{Ramanathan2023}.

The two detection mechanisms are complementary. For a large cavity operating away from resonance, the oscillating electron current is expected to play a more important role in microwave generation. Since the electromagnetic waves generated in this way propagate almost perpendicular to the metallic surface, a closed spherical shell should be the most efficient geometry for concentrating the radiation at its center. One would therefore expect that for a closed spherical metallic surface the microwaves generated at every point of the surface are directed toward the center; the microwave field is strongest at the center, where a detector placed there receives the largest signal. In Ref.~\cite{An2023RadioTelescopes}, An et al. modeled the dark-photon response of a metallic surface or reflector under a local planar approximation as oscillating electric-dipole surface elements driven by the dark photon, and computed the received signal by integrating the radiation from these elements.
However, curvature corrections to the induced surface current can be appreciable when the local radius of curvature is comparable to or smaller than the reduced electromagnetic wavelength \(\lambda/(2\pi)\). A general treatment of curvature corrections for arbitrary surfaces is beyond the scope of the present work. The response of a complete spherical shell driven by the dark-photon field is more tractable. The sphere is a highly symmetric geometry, and the boundary-value problem for a conducting spherical shell can be solved rigorously by expanding the fields in spherical harmonics, without resorting to a local planar or geometric-optics approximation. The spherical shell is thus both the optimally focusing geometry and the most tractable one for an exact treatment. Previous studies have discussed axion-induced electromagnetic fields in various geometries~\cite{Ouellet:2018nfr,Le:2021max,Jeong:2023bqb}, but a comprehensive treatment of the spherical metallic shell for the dark photon is still missing. This is one of the motivations for the present work, which aims to calculate the electromagnetic field inside the spherical cavity directly from the equations of motion.

A further motivation comes from the rapid development of Rydberg-atom-based microwave detection. Highly excited Rydberg states possess large electric-dipole matrix elements, which make Rydberg atoms sensitive and broadly tunable as microwave electrometers; demonstrations include vapor-cell electrometry~\cite{Thaicharoen2019}, a quantum superheterodyne receiver~\cite{Jing2020}, a waveguide-coupled spectrum analyzer covering 0--20~GHz~\cite{Meyer2021}, and an electric-field sensitivity of order $\rm 10~nV/(cm~Hz^{1/2})=10^{-6}\,\mathrm{V/(m~Hz^{1/2} }$) approaching the standard quantum limit~\cite{Tu2023}. The sensitivity of such a device is conventionally quoted in units of electric-field amplitude, so the measured quantity is essentially the local microwave field strength experienced by the atoms. Assessing the reach of a Rydberg detector embedded in a resonant or focusing structure therefore requires an accurate calculation of the internal microwave field, precisely what the exact treatment of the spherical shell provides. Comparisons with conventional electronic receivers, for instance, indicate that a Rydberg receiver can outperform them when a resonant or confining structure enhances the field sensed by the atoms~\cite{SantamariaBotello2022}. Along the same lines, Rydberg-based dark-photon searches have been proposed with a microwave cavity~\cite{Gue2023Rydberg}, with the BREAD dish antenna~\cite{Banerjee2025}, with a chip-scale superheterodyne receiver~\cite{Li2026Chip}, and with a terahertz Rydberg transducer~\cite{Chen2026Transducer}, all of which hinge on the microwave field strength inside the device.

In this work, we solve the dark-photon-modified Maxwell equations directly to obtain the ordinary electromagnetic field induced by dark photons in a conducting spherical cavity. In Sec.~\ref{sec:planar_input}, we begin with the dark-photon response in a planar conductor, review the conduction current, the wave equation, and the induced-field solution in plane-wave form, and extract the effective driving electric field amplitude at the boundary needed for the spherical-shell problem in the long-wavelength limit. We then express this driving field in spherical coordinates and show that its angular distribution on the sphere corresponds to the electric-dipole \(l=1,m=0\) mode. On this basis, in Sec.~\ref{sec:ideal_shell} we first discuss the boundary-matching solution for an ideal conducting spherical shell, giving both the regular solution without a central absorber and the ingoing-wave solution with an ideal absorber near the center, and compute the power flowing toward the center from the Poynting vector. We then extend the framework to a spherical shell with finite thickness and finite conductivity in Secs.~\ref{sec:finite_conductivity} and~\ref{sec:finite_absorbing}, explicitly retaining the dark-photon-induced particular solution and the homogeneous electromagnetic solution in the conducting layer, and solve for the mode coefficients in all regions by imposing the continuity of the tangential electric and magnetic fields at the inner and outer boundaries. This method can be used to compute the central-field amplification factor, the absorbed power, and the exterior radiated power as functions of frequency and shell thickness. Sections~\ref{sec:power} and~\ref{sec:conclusion} present the discussion and the conclusion, respectively.

\section{Dark-Photon-Induced Field from a Planar Conductor}
\label{sec:planar_input}

We first review the microwave field generated by the interaction of dark photons with a planar conductor, as in Ref.~\cite{An2023RadioTelescopes}.
The dark photon field $X^{J,\mu}$ (with field strength $ X^{J,\mu\nu}$) couples to the ordinary photon field $A^{J,\mu}$ (field strength $F^{J,\mu\nu}$) through a kinetic mixing term in the Lagrangian
\begin{align}
\mathcal L=-\frac 1 4 F^{J,\mu\nu}F^J_{\mu\nu}-\frac 1
4X^{J,\mu\nu} X^{J}_{\mu\nu} -\frac \chi 2 F^{J,\mu\nu} X^{J}_{\mu\nu}
+\frac {m_X^2} 2  X^{J,\mu} X^J_\mu-J^\mu A^J_\mu,
\end{align}
where $\chi$ is the small kinetic-mixing parameter, and $J_\mu$ is the charged current that couples to the normal photon. The superscript $J$ denotes the current eigenfields.

Our starting point is the Lagrangian for the mass eigenfields in vacuum, obtained by replacing $X^{J,\mu}\to X ^\mu-\chi A^{J,\mu}$ and diagonalizing the mass matrix of the photon and dark-photon fields
\begin{align}
\mathcal L =&-\frac 1 4 F^{\mu\nu}F_{\mu\nu}-\frac 1
4X^{\mu\nu}X_{\mu\nu}
+\frac {m_X^2} 2 X^2
-J^\mu(A_\mu-\chi X_\mu).
\end{align}
Terms of order $\chi^2$ have been neglected. Here
$F_{\mu\nu}=\partial_\mu A_\nu-\partial_\nu A_\mu$ and
$X_{\mu\nu}=\partial_\mu X_\nu-\partial_\nu X_\mu$ are the field strengths
of the photon and dark-photon mass eigenfields, respectively.
We use the metric $g_{\mu\nu}=\operatorname{diag}(1,-1,-1,-1)$, and
$J^\mu=(\rho,\mathbf J)$ denotes the physical electromagnetic four-current.
The electric fields are defined by $\mathbf E=-\nabla A^0-\partial_t\mathbf A$
and $\mathbf E'=-\nabla X^0-\partial_t\mathbf X$.
The interaction with charged matter is described by the term
$-J^\mu(A_\mu-\chi X_\mu)$.
The corresponding equations of motion are:
\begin{align}
  \nabla\cdot \EE=\rho\,, \quad& \nabla \times \EE+\partial_{t} \BB=0
  \label {eq:E}
\\
  \nabla\times \BB-\partial_{t} \EE=\mathbf J\,,\quad&  \nabla \cdot \BB=0
\label {eq:B}
  \\
  \nabla\cdot \EE'+ m_X^2 X^0= -\chi\rho\,, \quad& \nabla \times \EE'+\partial_{t} \BB'=0
\label {eq:Y}
\\
  \nabla\times \BB'-\partial_{t} \EE'+m_X^2 \mathbf X&= -\chi\mathbf J\,, \quad \nabla \cdot \BB'=0
\label {eq:Z}
\end{align}
Eqs.~\eqref{eq:E} and \eqref{eq:B} are the usual Maxwell equations, while Eqs.~\eqref{eq:Y} and \eqref{eq:Z} are the corresponding equations for the dark-photon fields.

The incident dark-photon field can be written in plane-wave form as
\begin{equation}
X^\mu(\mathbf r,t)
=
\tilde X^\mu
e^{i\mathbf k'\cdot\mathbf r-i\omega t},
\end{equation}
and the corresponding dark electric field is
\begin{equation}
\mathbf E'(\mathbf r,t)
=
\tilde{\mathbf E}'e^{i\mathbf k'\cdot\mathbf r-i\omega t}.
\end{equation}

The amplitude of the incident dark-photon field is determined by its
local energy density.
  Since the local virial velocity of the dark matter is about
  $v\sim 10^{-3}c$~\cite{Sikivie:1985yu,Turner:1990qx,Sikivie:1995dp}, the dark-photon spectrum has a very narrow bandwidth. For simplicity, we neglect this bandwidth and assume that the dark matter energy density is dominated by the rest mass of the dark-photon field.
In the nonrelativistic limit, the time-averaged energy density satisfies, in natural units,
\begin{equation}
\rho_{\mathrm{DP}}
\simeq
\frac{1}{2}m_X^2
\left|\tilde{\mathbf X}\right|^2
\simeq
\frac{1}{2}
\left|\tilde{\mathbf E}'\right|^2,
\label{eq:dp-energy-normalization}
\end{equation}
where $\rho_{\mathrm{DP}}$ denotes the local dark-photon energy density.
For the linearly polarized field considered here, the moduli of the
complex amplitudes correspond to the peak field amplitudes.

Assuming that dark photons constitute all of the local dark matter,
we adopt the benchmark energy density~\cite{Bovy:2012tw,Read:2014qva,deSalas:2020hbh}
\begin{equation}
\rho_{\mathrm{DP}}
=
0.3\,\mathrm{GeV/cm^3}
\simeq
4.8\times10^{-5}\,\mathrm{J/m^3}.
\label{eq:dp-density-benchmark}
\end{equation}
Expressed in SI units, the corresponding dark electric-field amplitude
is
\begin{equation}
\left|\tilde{\mathbf E}'\right|
\simeq
\sqrt{\frac{2\rho_{\mathrm{DP}}}{\epsilon_0}}
\simeq
3.3\times10^3\,\mathrm{V/m},
\label{eq:dp-electric-amplitude}
\end{equation}
where $\epsilon_0$ is the vacuum permittivity.
The numerical calculations below use the benchmark mixing parameter
$\chi=10^{-12}$, for which the effective driving-field amplitude is
\begin{equation}
|\chi|\left|\tilde{\mathbf E}'\right|
\simeq
3.3\times10^{-9}\,\mathrm{V/m}.
\label{eq:dp-effective-drive}
\end{equation}
These SI expressions are used only to specify the numerical
normalization; the remainder of this section retains natural units.

Because the dark photon couples to ordinary charges through kinetic mixing, the effective field driving the free charges in the conductor is not the ordinary electric field alone; the conduction current is therefore
\begin{equation}
\mathbf J=\sigma(\mathbf E-\chi\mathbf E'),
\label{eq:J-sigma-E}
\end{equation}
where \(\sigma\) is the conductivity.
Using current conservation and the equations of motion for the electric fields $\mathbf E$ and $\mathbf E'$, the dark-photon field induces a charge-density distribution $\rho$ inside the metal that, up to \(\mathcal O(\chi^2)\), satisfies
\begin{equation}
\frac{\partial\rho}{\partial t}
+
\sigma\rho
+
\sigma\chi m_{X}^2 X^0=0,
\end{equation}
with the solution $\rho(\mathbf r,t)=-\beta \chi m_X^2 X^0(\mathbf r,t)$, where $\beta=\frac{\sigma}{\sigma-i\omega}$.
A homogeneous solution may also be present; it decays on a time scale $1/\sigma$ and can be ignored for a good conductor.
The electric field inside the conductor satisfies the wave equation
\begin{equation}
\label{eq:conductor_wave_equation}
\nabla^2\mathbf E
-
\frac{\partial^2\mathbf E}{\partial t^2}
-
\sigma\frac{\partial\mathbf E}{\partial t}
=
\nabla\rho
-
\sigma\chi
\frac{\partial\mathbf E'}{\partial t}.
\end{equation}
The electric field solution inside an infinite metallic plate can be written as
\begin{equation}
\label{eq:E_in_amplitude}
\mathbf E_{\rm in}(x)
=
\tilde{\mathbf E}_{\rm in}e^{i\mathbf k'\cdot\mathbf r-i\omega t},
\end{equation}
with
\begin{equation}
\tilde{\mathbf E}_{\rm in}
=
i\chi\alpha\omega\tilde{\mathbf X}
-
i\chi(\beta+\alpha-\beta\alpha)\mathbf k'\tilde X_0,\quad
\alpha=
\frac{i\omega\sigma}{m_X^2+i\omega\sigma}.
\label{eq:E-in-solu}
\end{equation}
The conduction current associated with this solution
  can be written as
$\mathbf J_{\rm bulk}(\mathbf r,t)=\tilde{\mathbf J}_{\rm bulk}e^{i\mathbf k'\cdot\mathbf r-i\omega t}$.
Substituting Eq.~\eqref{eq:E-in-solu} and
$\tilde{\mathbf E}'=i\omega\tilde{\mathbf X}-i\mathbf k'\tilde X_0$
into Eq.~\eqref{eq:J-sigma-E} gives
\begin{equation}
\label{eq:J-bulk-finite-sigma}
\begin{aligned}
\tilde{\mathbf J}_{\rm bulk}
&=\sigma\chi(1-\alpha)
\left[-i\omega\tilde{\mathbf X}
+i(1-\beta)\mathbf k'\tilde X_0\right]\\[2pt]
&=-\chi m_X^2\alpha
\left[\tilde{\mathbf X}
+\frac{i\mathbf k'\tilde X_0}{\sigma-i\omega}\right].
\end{aligned}
\end{equation}
In the perfect-conductor limit $\sigma\to\infty$ at fixed frequency and fixed
dark-photon background, $\alpha\to1$ and the term proportional to
$(\sigma-i\omega)^{-1}$ in $\tilde{\mathbf J}_{\rm bulk}$ vanishes, so that
$\tilde{\mathbf J}_{\rm bulk}\to-\chi m_X^2\tilde{\mathbf X}$.
The current therefore remains finite, whereas the field acting on charges,
$\tilde{\mathbf E}_{\rm in}-\chi\tilde{\mathbf E}'=\tilde{\mathbf J}_{\rm bulk}/\sigma$,
vanishes as $1/\sigma$.
We note that the nonzero limiting current was overlooked in Ref.~\cite{An2023RadioTelescopes}, where it was inadvertently set to zero; here we retain it explicitly.
The nonvanishing current can also be understood using the interaction eigenfield formalism.
The interaction eigenfield is
$A^{J,\mu}=A^\mu-\chi X^\mu$, and the dark-photon background enters its
Maxwell equations as an effective source $J_{\rm eff}^\mu=+\chi m_X^2X^\mu$ to the same order in $\chi$.
The physical bulk current therefore cancels the effective source current
in the perfect-conductor limit, $\mathbf J_{\rm bulk}+\mathbf J_{\rm eff}\to0$.
For a conductor of finite conductivity with boundaries,
there can also be additional homogeneous electromagnetic field solutions and their associated skin
currents to be determined by the boundary conditions.

In the perfect-conductor approximation, once the electric field inside the metal is known, the field outside follows from the conductor boundary conditions. Since dark photons in the galactic halo are nonrelativistic ({with a velocity dispersion $v\sim 10^{-3}c$}), the wave number $k'$ of the dark photon is much smaller than the wave number $k=\omega\sim m_X$ of an ordinary photon in vacuum. The electromagnetic field inside the metal has the same wave number as the dark photon. From the continuity of the tangential electric field, the wave number $k_\perp$ perpendicular to the surface in vacuum is much larger (by a factor of about $10^{3}$) than the wave number $k_\parallel$ parallel to the surface, since $k=\sqrt{k_\parallel^2+k_\perp^2}\sim 10^3 k_\parallel$. Thus the wave generated in vacuum propagates almost perpendicular to the surface. The electric field perpendicular to the surface then follows from the transversality condition $\nabla\cdot \mathbf E=0$. With this electric-field solution, the magnetic fields inside and outside the metal follow from the Maxwell equations \eqref{eq:E}--\eqref{eq:B}, and the boundary condition on the magnetic field determines the surface currents. The electromagnetic wave outside the metal is in fact generated by these oscillating surface currents. In the thin-plate approximation, the total surface currents on the two sides of an infinitesimal area element \(\Delta S\) of the plate can be represented by an effective dipole,
\begin{equation}
\dot{\mathbf p}
=
-2i\chi m_X\mathbf X_{\parallel}\Delta S.
\end{equation}
Here \(\mathbf X_{\parallel}\) is the projection of the dark-photon vector potential onto the local tangent plane of the metallic surface.

In Ref.~\cite{An2023RadioTelescopes}, the far-field radiation of the infinitesimal dipoles on a dish antenna is integrated to approximate the wave generated by the interaction of dark photons with the dish. This approximation is good for a dish with a large radius.
However, this effective surface current or infinitesimal electric dipole arises from a local planar approximation. Applying it directly to a conducting surface with moderate finite curvature, such as a small spherical shell of a laboratory haloscope, may miss corrections due to finite curvature, surface charge distribution, and near-field boundary matching. In particular, when the target quantity is not far-zone radiation but the near field inside the shell and the power flowing toward the center, a far-field integral over surface-element dipoles may not be a good approximation. In the following sections, we solve the electromagnetic fields induced by the interaction of an incoming dark-photon field with a spherical metallic shell directly from the equations of motion.
\section{Boundary-Matching Solution for an Ideal Conducting Spherical Shell}
\label{sec:ideal_shell}
We first consider a perfectly conducting spherical shell in the zero-thickness limit, as in Ref.~\cite{An2023RadioTelescopes}, and then a finite-thickness shell of normal metal. To avoid notational confusion in the later discussion of a finite-thickness shell, we denote the inner cavity of the shell by region \(c\), the conducting shell layer by region \(s\), and the exterior of the shell by region \(o\). For a finite-thickness shell, these regions correspond to
\begin{equation}
c:\ r<b,\qquad
s:\ b<r<a,\qquad
o:\ r>a.
\end{equation}
In the ideal zero-thickness shell, the inner and outer boundaries merge at a single radius \(R\).

As noted above, dark photons in the galactic halo have a velocity dispersion of only about $10^{-3}c$, so the dark-photon field is nonrelativistic; the wavelength of a $100\,\mu$eV dark photon is about 10~m, much larger than a typical laboratory haloscope. The wave number $|\mathbf k'|$ of the dark photon is also much smaller than the wave number $|\mathbf k|\sim \omega$ of an ordinary photon. When the shell size \(a\) satisfies \(|\mathbf k'|a\ll1\), the dark-photon field can be regarded as spatially uniform over the scale of the shell. It is then sufficient to take $\mathbf k'\to 0$ and retain only the time dependence of the dark-photon field.

\subsection{Solutions Inside and Outside an Ideal Thin Conducting Shell}

By symmetry, the positive \(z\) direction may be chosen to coincide with the dark-photon polarization. The electric-field solution inside the perfectly conducting metal, Eq.~\eqref{eq:E-in-solu}, applies directly for a shell of finite thickness. Taking the zero-thickness limit and using the continuity of the tangential electric field across the surface, the tangential electric field on the ideal shell is
\begin{equation}
E_{\theta,R}
=
i\chi\alpha\omega\tilde X_z(-\sin\theta)
=
-E_{0z}\sin\theta,
\qquad
|E_{0z}|=|i\chi\alpha\omega\tilde X_z|\simeq 3.3\times10^{-9}\ {\rm V/m}.
\end{equation}
For convenience in the subsequent power estimates and numerical calculations, SI units are used from this point onward.
In vacuum, the wave number and wave impedance are defined as
\begin{equation}
k_0=\omega\sqrt{\mu_0\epsilon_0},
\qquad
\eta_0=\sqrt{\frac{\mu_0}{\epsilon_0}}.
\label{eq:vacuum-impedance}
\end{equation}
The electromagnetic field inside the sphere is then a solution of the Maxwell equations with the tangential electric field at the shell prescribed as a boundary condition.
Since the boundary drive is independent of the azimuthal angle \(\phi\), and the tangential electric field is along \(\hat{\boldsymbol\theta}\) and proportional to \(\sin\theta\), the excitation is an axisymmetric electric-dipole mode.  For such a mode, the ordinary electromagnetic field solution can be written as
\begin{equation}
\mathbf E
=
E_r(r)\cos\theta\,\hat{\mathbf r}
+
E_\theta(r)\sin\theta\,\hat{\boldsymbol\theta},
\qquad
\mathbf H
=
H(r)\sin\theta\,\hat{\boldsymbol\phi}.
\end{equation}
Note that the current on the shell is not uniformly distributed; current conservation therefore requires a nonuniform surface charge density, in contrast to the planar case.

Inserting this ansatz into the Maxwell equations, one obtains the
corresponding field solution
\begin{align}
H_\phi(r,\theta)
=&
Cz_1(k_0r)\sin\theta,
\label{eq:Hphi-ideal}
\\
E_\theta(r,\theta)
=&
\frac{C}{i\omega\epsilon_0 r}
\frac{d}{dr}\left[rz_1(k_0r)\right]\sin\theta,
\label{eq:Etheta-ideal}
\\E_r(r,\theta)
=&
-\frac{2C}{i\omega\epsilon_0 r}
z_1(k_0r)\cos\theta .
\label{eq:Er-ideal}
\end{align}
Here \(z_1\) may be chosen as a linear combination of the first-order spherical Bessel functions of the first and second kinds, \(j_1\) and \(y_1\), or as the spherical Hankel functions $h_1^{(1,2)}$.  The solution contains a nonzero radial electric-field component, which can be important in the near field. Its presence does not imply a nonradial time-averaged energy flux: for real frequency in vacuum, Eqs.~\eqref{eq:Hphi-ideal}--\eqref{eq:Er-ideal} give \(\operatorname{Re}(E_rH_\phi^*)=0\), so the time-averaged tangential Poynting flux vanishes. A single ingoing or outgoing spherical Hankel mode therefore carries a radial mean Poynting flux wherever this flux is nonzero, whereas the regular standing-wave solution has zero time-averaged net power flow.

In the absence of a central absorber, regularity at the origin requires $z_1=j_1$ in Eqs.~(\ref{eq:Hphi-ideal})--(\ref{eq:Er-ideal}). Using the boundary condition at the shell surface,
\begin{equation}
E_\theta(R,\theta)=-E_{0z}\sin\theta ,
\end{equation}
the mode coefficient in region $c$ can be written as
\begin{equation}
C_c^{(0)}
=
-E_{0z}i\omega\epsilon_0R
\left[
\sin(k_0R)
+
\frac{\cos(k_0R)}{k_0R}
-
\frac{\sin(k_0R)}{(k_0R)^2}
\right]^{-1}.
\end{equation}

Since
\begin{equation}
j_1(x)
=
\frac{1}{2}
\left[
h_1^{(1)}(x)+h_1^{(2)}(x)
\right],
\end{equation}
this solution corresponds to an equal-amplitude superposition of inward- and outward-propagating spherical waves, i.e., a standing wave inside the spherical cavity. In the ideal lossless case, the time-averaged net radial power flow therefore vanishes.

When $k_0R$ takes a nonzero root of
\begin{equation}
k_0R\cos(k_0R)
+
\left[(k_0R)^2-1\right]\sin(k_0R)
=
0,\label{eq:EigenEq-Ideal}
\end{equation}
the denominator of the above mode coefficient vanishes. This is the eigenmode condition for the $l=1,m=0$ mode of the spherical cavity. In the ideal lossless model, the driven electric-field amplitude therefore formally diverges at the corresponding eigenfrequencies. We will see below that, for a shell with finite conductivity, Ohmic losses and the associated boundary corrections regularize this ideal divergence, so that the divergence is replaced by a resonance peak of finite amplitude.

To describe the situation in which the shell radiates inward and the wave is absorbed by a detector at the center, we assume a central spherical absorber of radius $R_d$ that continuously absorbs the ingoing electromagnetic wave. Therefore, in region \(c\) we choose \(h_1^{(2)}\), which represents an ingoing spherical wave. Note that \(h_1^{(2)}(k_0 r)\) diverges at \(r=0\); the central absorber cannot therefore be treated as strictly pointlike but must have a finite size. Correspondingly, the inner-region solution applies for \(R_d<r<R\). In the exterior region we choose \(h_1^{(1)}\), which is appropriate for outgoing waves propagating to infinity.
For notational simplicity, we write $E_0\equiv E_{0z}$ for the complex amplitude of the driving electric field.
Substituting this solution into the boundary conditions gives the coefficients $C$ in regions \(c\) and \(o\):
\begin{equation}
C_c
=
-E_0 i\omega\epsilon_0 R e^{ik_0R}
\left(
i+\frac{1}{k_0R}
-\frac{i}{(k_0R)^2}
\right)^{-1},
\end{equation}
\begin{equation}
C_o
=
-E_0 i\omega\epsilon_0 R e^{-ik_0R}
\left(
-i+\frac{1}{k_0R}
+\frac{i}{(k_0R)^2}
\right)^{-1}.
\end{equation}
\subsection{Effective Surface Current Density}
Once the fields inside and outside the shell are known, the effective surface current density on the sphere can be computed and compared with the current previously obtained for a planar thin metal plate. From the jump condition for the tangential magnetic field,
\begin{equation}
\mathbf K_s
=
\hat{\mathbf r}\times
(\mathbf H_o-\mathbf H_c),
\end{equation}
and since the magnetic field in the present problem has only a \(\phi\) component,
\begin{equation}
K_{s,\theta}
=
H_{c,\phi}-H_{o,\phi}.
\end{equation}
Substituting the solutions in regions \(c\) and \(o\) gives
\begin{equation}
K_{s,\theta}(\theta)
=
2E_0\omega\epsilon_0R
\frac{(k_0R)^3}
{(k_0R)^4-(k_0R)^2+1}
\sin\theta .
\end{equation}

To compare the spherical result with the planar thin-conductor
approximation, we introduce $K_{\mathrm{pl}}$ as the complex amplitude
coefficient of the effective surface current density, with the angular
dependence factored out. The subscript $\mathrm{pl}$ denotes the planar
approximation. In the perfect-conductor limit, combining the surface
currents on the two sides of the thin plate gives
\begin{equation}
K_{\mathrm{pl}}
=
\frac{2E_0}{\eta_0}
=
2\epsilon_0 c E_0.
\label{eq:Kpl_definition}
\end{equation}

Here, $\eta_0$ is the vacuum wave impedance defined in \eqref{eq:vacuum-impedance}.
$K_{\mathrm{pl}}$ has units of $\mathrm{A/m}$, and the
factor of two accounts for the surface-current contributions from both
sides of the plate. For the $z$-polarized drive considered here, the
projection onto the local tangent plane gives a $\theta$-directed
surface current density $K_{\mathrm{pl}}\sin\theta$ in the local planar
approximation. Writing the spherical result as
$K_{s,\theta}(\theta)=K_{\mathrm{sph}}\sin\theta$, the correction due to
spherical geometry under the same driving conditions can therefore be
expressed as
\begin{equation}
    K_{\mathrm{sph}}
    =
    F(k_0R)K_{\mathrm{pl}},
\end{equation}
where
\begin{equation}
    F(k_0R)
    =
    \frac{(k_0R)^4}
    {(k_0R)^4-(k_0R)^2+1},
    \label{eq:curvature_factor}
\end{equation}
with \(R\) the shell radius and \(k_0\) the free-space wave number.
The factor \(F(k_0R)\) quantifies the correction to the effective surface current density due to the spherical curvature.

When \(k_0R\ll 1\),
\begin{equation}
    F(k_0R)\simeq (k_0R)^4,
\end{equation}
so the spherical result is much smaller than the planar one, showing that curvature effects cannot be neglected when the sphere is much smaller than the wavelength. When \(k_0R\sim 1\), the correction factor may still differ appreciably from unity. In particular, \(F(k_0R)\) reaches its maximum at
\begin{equation}
    k_0R=\sqrt{2}
\end{equation}
with
\begin{equation}
    F_{\max}=\frac{4}{3},
\end{equation}
so the spherical result can exceed the planar result by at most about \(33.3\%\) at $\theta =\pi/2$.

In the large-size limit \(k_0R\gg 1\), Eq.~\eqref{eq:curvature_factor} can be expanded as
\begin{equation}
    F(k_0R)
    =
    1+\frac{1}{(k_0R)^2}
    +\mathcal{O}\left((k_0R)^{-6}\right).
\end{equation}
As \(k_0R\) increases, the local spherical surface gradually approaches a plane and the planar result is recovered.

\begin{figure}[!htbp]
    \centering
    \makebox[\textwidth][c]{%
        \includegraphics[
            width=0.72\textwidth,
            height=0.32\textheight,
            keepaspectratio
        ]{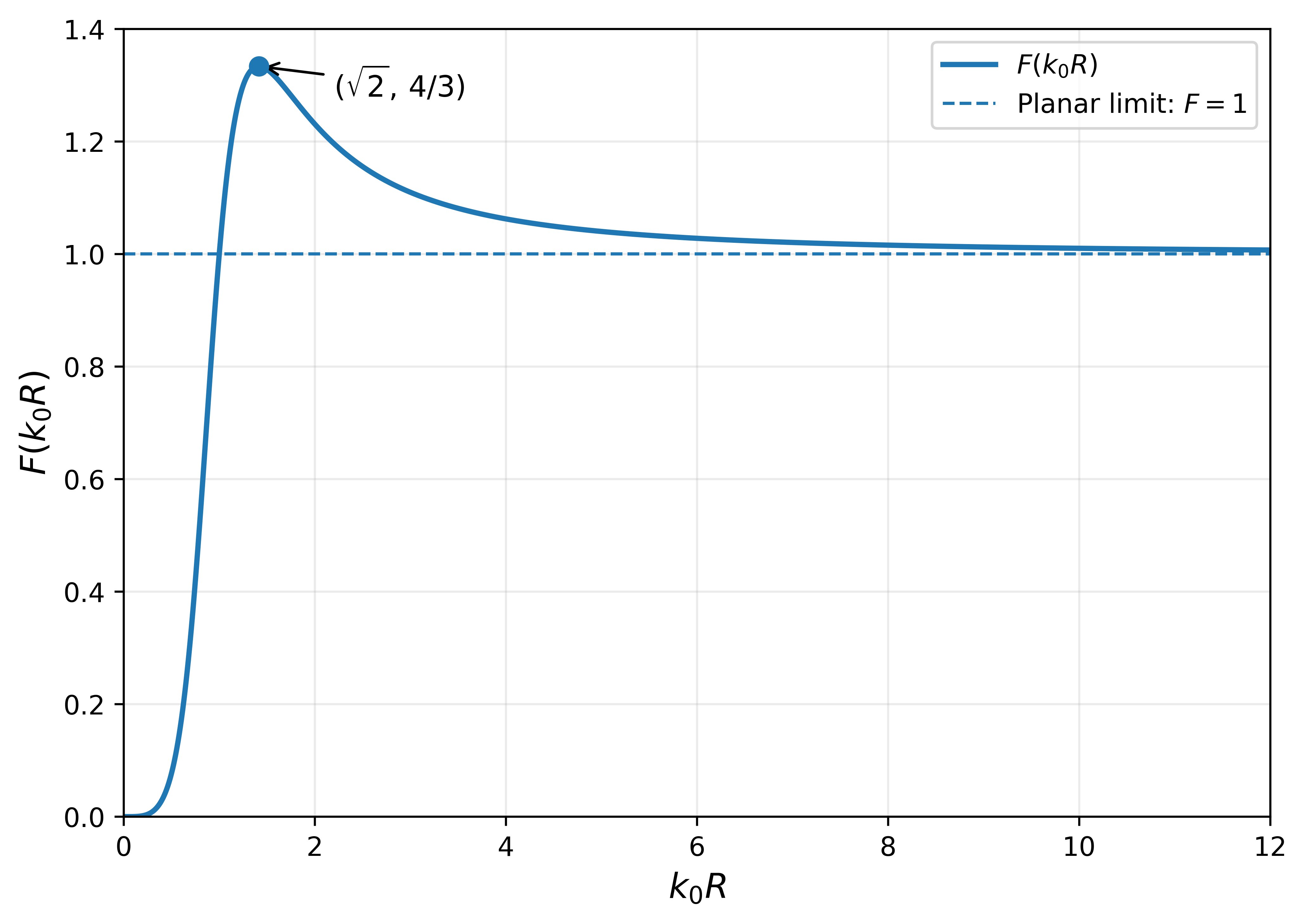}
    }
    \tiny
    \caption{Correction factor \(F(k_0R)\) for the effective surface current density of the spherical shell. The horizontal dashed line \(F=1\) denotes the planar limit. As \(k_0R\) increases, the spherical result approaches the planar approximation.}
    \label{fig:F_k0R}
\end{figure}

As shown in Fig.~\ref{fig:F_k0R}, after reaching its maximum at
\(k_0R=\sqrt{2}\), the correction factor \(F(k_0R)\) approaches unity as
\(k_0R\) increases. For the typical parameter range considered in this work,
we take the shell radius to be \(R=0.5\,\mathrm{m}\) and the frequency range
to be \(f=12\text{--}24\,\mathrm{GHz}\). Using \(k_0=2\pi f/c\), these
parameters correspond to
\begin{equation}
    125.8 \lesssim k_0R \lesssim 251.5.
\end{equation}
Throughout this frequency range, \(k_0R\gg1\), so the system lies well within
the large-size limit. In this regime the deviation of \(F(k_0R)\) from unity
is very small, confirming that the planar approximation reproduces the effective
surface current density on the spherical shell accurately for the parameters
considered here.

\subsection{Power Flowing Toward the Central Absorber}
\label{sec:ideal_absorbing_power}
To compute the power received by a central absorber, consider the absorbing sphere of radius \(r=R_d\).
The time-averaged Poynting vector is
\begin{equation}
\langle \mathbf S\rangle
=
\frac12 \mathrm{Re}\left(\mathbf E_c\times \mathbf H_c^*\right).
\end{equation}
It is convenient to introduce the corresponding complex power through the
sphere of radius \(R_d\),
\begin{equation}
\mathcal P(R_d)
=
\int_{r=R_d}
\frac12
E_{c,\theta}H_{c,\phi}^*
\,dA .
\end{equation}
This gives
\begin{equation}
\mathcal P(R_d)
=
-\frac{4\pi\eta_0 |C_c|^2}{3k_0^2}
+
i\frac{4\pi\eta_0 |C_c|^2}{3k_0^5R_d^3}.
\end{equation}
The real part represents the active radial power, with the outward direction
taken as positive, while the imaginary part represents the reactive power
associated with near-field energy storage.
Since \(h_1^{(2)}\) represents an ingoing wave propagating toward the center, the real part is negative, indicating that the energy flows toward the center. The active power received by the absorber is therefore
\begin{equation}
P_{\rm in}
=
-\mathrm{Re}\,\mathcal P(R_d)
=
\frac{4\pi\eta_0 |C_c|^2}{3k_0^2} = \frac {4\pi R^2}{3\eta_0}F(k_0 R)|E_{0}|^2.
\label{eq:P-ideal}
\end{equation}
For fixed frequency and driving-field amplitude, the absorbed power per unit shell area, $P_{\rm in}/(4\pi R^2)$, is proportional to $F(k_0R)$ and reaches its maximum at $k_0R=\sqrt{2}$, where $F_{\max}=4/3$. The total absorbed power, however, includes the additional area factor $R^2$ and increases monotonically with $R$ in the present idealized model; it therefore has no maximum at a finite shell radius under these conditions.
In the high-frequency limit or large $R$ limit, \(k_0R\gg1\),
\begin{equation}
F(k_0 R)=\frac{(k_0R)^4}
{(k_0R)^4-(k_0R)^2+1}
\simeq 1,
\end{equation}
and hence
\begin{equation}
\label{eq:Pin_high_frequency}
P_{\rm in}
\simeq
\frac{4\pi R^2}{3\eta_0}|E_{0}|^2 =\frac{A_{\rm s}}{3\eta_0}|E_{0}|^2,
\end{equation}
where \(A_{\rm s}\) is the area of the sphere. This result has the same area-scaling form as the power estimate of Horns et al.~\cite{Horns2013} for the dish-antenna method.

\section{Spherical Shell with Finite Thickness and Finite Conductivity}
\label{sec:finite_conductivity}

The previous section discussed an exact solution for an ideal thin conducting spherical shell by directly solving the equations of motion together with the electric-field boundary-matching condition. In this approximation, the conductor is treated as a zero-thickness boundary, and the dark-photon-induced effect is represented by a tangential electric-field boundary condition on the sphere. This model yields an analytic expression for the power concentrated by the shell toward the central absorber and recovers the area-scaling power estimate when \(k_0R\gg1\). However, in the absence of an absorber, the electric field formally diverges at the resonant frequency because the ideal lossless shell provides no dissipation. Real conducting shells have finite thickness and finite conductivity, which introduce dissipation and keep the electromagnetic field finite at resonance. Electromagnetic fields penetrate into the conductor and decay over the scale of the skin depth, corresponding to the homogeneous solution of Eq.~\eqref{eq:conductor_wave_equation}. To study the resonant response, one must therefore include both the finite conductivity and the finite thickness of the shell.

From the homogeneous part of Eq.~\eqref{eq:conductor_wave_equation}, the complex wave number and wave impedance in the conductor are
\begin{equation}
k_s^2=\omega^2\mu\epsilon+i\omega\mu\sigma,
\qquad
\eta_s=\frac{\omega\mu}{k_s}=\frac{k_s}{\omega\epsilon+i\sigma}.
\end{equation}
For good conductors, \(\sigma\gg\omega\epsilon\),
\begin{equation}
k_s\simeq \frac{1+i}{\delta},
\qquad
\delta=\sqrt{\frac{2}{\omega\mu\sigma}},
\label{eq:ks-delta}
\end{equation}
where \(\delta\) is the skin depth.

Following Jackson's multipole expansion in vector spherical wave functions~\cite[p.~431]{Jackson1998}, in the frequency domain $\mathbf r\cdot \mathbf E$ and $\mathbf r\cdot \mathbf B$ each satisfy the Helmholtz equation in a homogeneous source-free region, and the electromagnetic field can be written as a superposition of electric and magnetic multipole modes,
\begin{align}
\mathbf H
=&
\sum_{l,m}
\left[
a_E(l,m) f_l(kr)\mathbf X_{lm}
-\frac{i}{k}a_M(l,m)
\nabla\times
\left(
g_l(kr)\mathbf X_{lm}
\right)
\right],
\label{eq:H-Solu}
\\
\mathbf E
=&
\eta
\sum_{l,m}
\left[
\frac{i}{k}a_E(l,m)
\nabla\times
\left(
f_l(kr)\mathbf X_{lm}
\right)
+
a_M(l,m)g_l(kr)\mathbf X_{lm}
\right].
\label{eq:E-Solu}
\end{align}
Here \(\mathbf X_{lm}=-i\frac{\mathbf r \times \nabla  Y_{lm}(\theta,\phi)}{\sqrt{l(l+1)}}\) is the vector spherical harmonic, \(f_l(kr)\) and \(g_l(kr)\) are the corresponding radial functions constructed from linear combinations of the spherical Bessel function $j_l(x)$ or the spherical Hankel functions $h_l^{(1,2)}$, and \(a_E(l,m)\) and \(a_M(l,m)\) are the coefficients of the electric (TM) and magnetic (TE) multipole modes of order $(l,m)$. The parameters \(k\) and \(\eta\) are the wave number and wave impedance in the homogeneous region. In the vacuum regions \(k=k_0\) and \(\eta=\eta_0\), while in the homogeneous solution inside the conducting layer \(k=k_s\) and \(\eta=\eta_s\). This expansion is widely used, for example, in the scattering of electromagnetic plane waves by spherical shells~\cite{Chu1969Shell}, and forms the basis of the mode representation used below.

As in the previous section, the particular solution Eq.~\eqref{eq:E-in-solu} for the ordinary electric field directly induced by the dark-photon field inside the conducting layer carries over and is recast in spherical coordinates as
\begin{equation}
\mathbf E_p
=
E_{0}
\left(
\cos\theta\,\hat{\mathbf r}
-
\sin\theta\,\hat{\boldsymbol\theta}
\right).
\end{equation}
This particular solution is independent of the azimuthal angle \(\phi\), which implies that the induced fields in the cavity, in the shell, and in the exterior region all have \(m=0\).
Note that for $l=1$, $\mathbf X_{10}=i\sqrt{\frac 3{8\pi}}\sin\theta\hat{\boldsymbol \phi}$ and $\nabla \times (f(r)\mathbf X_{10})=i\sqrt{\frac 3{8\pi}}[\frac {2f(r)}r\cos \theta \hat {\mathbf r}-\frac {\mathrm d(r f)}{r\mathrm d r}\sin\theta\hat {\boldsymbol  \theta}]$. $\mathbf E_p$ has only $\sin\theta\hat {\boldsymbol\theta}$ and $\cos\theta\hat {\mathbf r}$ components, and thus generates the electric-dipole \(l=1\) modes in the solution through the boundary conditions.

For compact notation, we define
\begin{equation}
D^{(j)}(x)=\frac{1}{x}\frac{d}{dx}\left[xj_1(x)\right],\qquad
D^{(h)}_1(x)=\frac{1}{x}\frac{d}{dx}\left[xh_1^{(1)}(x)\right],
\qquad
D^{(h)}_2(x)=\frac{1}{x}\frac{d}{dx}\left[xh_1^{(2)}(x)\right]
\end{equation}
for convenience below.
The remainder of this section focuses only on the hollow cavity with a thin conducting shell of finite conductivity; the treatment of the cavity with a central absorber will be deferred to the next section.

\subsection{Mode Expansions in the Cavity, Conducting Layer, and Exterior Region}
\label{sect:hollow-cavity}

In what follows, the subscript \(\mathrm{reg}\) denotes quantities for the hollow cavity, while the subscript
\(\mathrm{abs}\)  denotes quantities for the cavity with an ideal central absorber in the next section. These subscripts are applied to the mode coefficients and boundary matrices.

In region \(c\), when there is no absorber at the center, the radial function is chosen as \(j_1(k_0r)\) to ensure regularity at the center  and the solution reads
\begin{align}
\label{eq:finite_Ec_regular}
\mathbf E_c
=&
A_{c,\mathrm{reg}}
\left[
\frac{2j_1(k_0r)}{k_0r}\cos\theta\,\hat{\mathbf r}
-
D^{(j)}(k_0r)\sin\theta\,\hat{\boldsymbol\theta}
\right],
\\
\label{eq:finite_Hc_regular}
\mathbf H_c
=&
-\frac{iA_{c,\mathrm{reg}}}{\eta_0}
j_1(k_0r)\sin\theta\,\hat{\boldsymbol\phi},
\end{align}
where \(A_{c,\mathrm{reg}}\) is an unknown constant to be determined by the boundary conditions. In the conducting layer \(s\), the total field consists of the dark-photon-induced particular solution and the homogeneous ordinary electromagnetic solution, which is a linear combination of the ingoing and outgoing spherical wave solutions with unknown constants $A_{s,\mathrm{reg}}^{(1)}$ and $A_{s,\mathrm{reg}}^{(2)}$:
\begin{equation}
\begin{aligned}
\mathbf E_s
&=
E_{0}
\left(
\cos\theta\,\hat{\mathbf r}
-
\sin\theta\,\hat{\boldsymbol\theta}
\right)
+
A_{s,\mathrm{reg}}^{(1)}
\left[
\frac{2h_1^{(1)}(k_sr)}{k_sr}\cos\theta\,\hat{\mathbf r}
-
D^{(h)}_1(k_sr)\sin\theta\,\hat{\boldsymbol\theta}
\right]
\\
&\quad+
A_{s,\mathrm{reg}}^{(2)}
\left[
\frac{2h_1^{(2)}(k_sr)}{k_sr}\cos\theta\,\hat{\mathbf r}
-
D^{(h)}_2(k_sr)\sin\theta\,\hat{\boldsymbol\theta}
\right].
\label{eq:Es}
\end{aligned}
\end{equation}
The corresponding magnetic field is
\begin{equation}
\mathbf H_s
=
-\frac{i}{\eta_s}
\left[
A_{s,\mathrm{reg}}^{(1)}h_1^{(1)}(k_sr)
+
A_{s,\mathrm{reg}}^{(2)}h_1^{(2)}(k_sr)
\right]
\sin\theta\,\hat{\boldsymbol\phi}.
\label{eq:Hs}
\end{equation}
In the exterior region \(o\), the radial function in \eqref{eq:H-Solu} and \eqref{eq:E-Solu} is chosen as \(h_1^{(1)}(k_0r)\) with an overall normalization constant $A_{o,\mathrm{reg}}$, representing a wave propagating outward to infinity. Thus, the electric and magnetic fields can be expressed as
\begin{align}
\mathbf E_o
=&
A_{o,\mathrm{reg}}
\left[
\frac{2h_1^{(1)}(k_0r)}{k_0r}\cos\theta\,\hat{\mathbf r}
-
D^{(h)}_1(k_0r)\sin\theta\,\hat{\boldsymbol\theta}
\right],
\label{eq:Eo}
\\
\mathbf H_o
=&
-\frac{iA_{o,\mathrm{reg}}}{\eta_0}
h_1^{(1)}(k_0r)\sin\theta\,\hat{\boldsymbol\phi}.
\label{eq:Ho}
\end{align}

At the two interfaces of the finite-conductivity spherical shell, the tangential components of the ordinary electromagnetic field are continuous. At the inner boundary \(r=b\),
\begin{equation}
E_{c,\theta}(b,\theta)=E_{s,\theta}(b,\theta),
\qquad
H_{c,\phi}(b,\theta)=H_{s,\phi}(b,\theta),
\end{equation}
and at the outer boundary \(r=a\),
\begin{equation}
E_{s,\theta}(a,\theta)=E_{o,\theta}(a,\theta),
\qquad
H_{s,\phi}(a,\theta)=H_{o,\phi}(a,\theta).
\end{equation}
All tangential fields contain the common angular factor \(\sin\theta\), which can be divided out. The boundary conditions therefore reduce to four linear equations for \(A_{c,\mathrm{reg}},A_{s,\mathrm{reg}}^{(1)},A_{s,\mathrm{reg}}^{(2)},A_{o,\mathrm{reg}}\).

To simplify the notation, we define
\begin{align}
j_{c,b}=j_1(k_0b),
\qquad&
d_{c,b}=D^{(j)}(k_0b),
\\
h_{s,b}^{(1)}=h_1^{(1)}(k_sb),
\qquad&
h_{s,b}^{(2)}=h_1^{(2)}(k_sb),
\\
d_{s,b}^{(1)}=D^{(h)}_1(k_sb),
\qquad&
d_{s,b}^{(2)}=D^{(h)}_2(k_sb).
\end{align}
at the inner boundary \(r=b\),
and define
\begin{align}
h_{s,a}^{(1)}=h_1^{(1)}(k_sa),
\qquad
h_{s,a}^{(2)}=h_1^{(2)}(k_sa),
\\
d_{s,a}^{(1)}=D^{(h)}_1(k_sa),
\qquad
d_{s,a}^{(2)}=D^{(h)}_2(k_sa),
\\
h_{o,a}=h_1^{(1)}(k_0a),
\qquad
d_{o,a}=D^{(h)}_1(k_0a).
\end{align}
at the outer boundary \(r=a\).
The subscripts \(c,s,o\) in these equations denote the cavity, conducting layer, and exterior region, respectively, while the subscripts \(b,a\) denote values evaluated at the inner and outer boundaries, respectively. These symbols are therefore boundary values of the radial functions introduced above.

The four boundary conditions can be written in matrix form as
\begin{equation}
\mathbf M_{\mathrm{reg}}
\begin{pmatrix}
A_{c,\mathrm{reg}}\\
A_{s,\mathrm{reg}}^{(1)}\\
A_{s,\mathrm{reg}}^{(2)}\\
A_{o,\mathrm{reg}}
\end{pmatrix}
=
\begin{pmatrix}
E_{0}\\
0\\
-E_{0}\\
0
\end{pmatrix},
\end{equation}
where
\begin{equation}
\mathbf M_{\mathrm{reg}}=
\begin{pmatrix}
d_{c,b} & -d_{s,b}^{(1)} & -d_{s,b}^{(2)} & 0 \\
\dfrac{j_{c,b}}{\eta_0} & -\dfrac{h_{s,b}^{(1)}}{\eta_s} & -\dfrac{h_{s,b}^{(2)}}{\eta_s} & 0 \\
0 & d_{s,a}^{(1)} & d_{s,a}^{(2)} & -d_{o,a} \\
0 & \dfrac{h_{s,a}^{(1)}}{\eta_s} & \dfrac{h_{s,a}^{(2)}}{\eta_s} & -\dfrac{h_{o,a}}{\eta_0}
\end{pmatrix}.
\label{eq:M-reg}
\end{equation}
Thus the four mode-expansion coefficients are compactly expressed as
\begin{equation}
\begin{pmatrix}
A_{c,\mathrm{reg}}\\
A_{s,\mathrm{reg}}^{(1)}\\
A_{s,\mathrm{reg}}^{(2)}\\
A_{o,\mathrm{reg}}
\end{pmatrix}
=
\mathbf M_{\mathrm{reg}}^{-1}
\begin{pmatrix}
E_{0}\\
0\\
-E_{0}\\
0
\end{pmatrix}.
\label{eq:A-reg-solu}
\end{equation}

For the finite-conductivity spherical-shell system considered here, with the time dependence taken as \(e^{-i\omega t}\), the resonances are associated with the zeros of the determinant of the boundary matrix, \(\det \mathbf M_{\mathrm{reg}}(\omega)\), in the complex-frequency plane. Owing to finite Ohmic dissipation, which gives $k_s$ a nonzero imaginary part (Eq.~\eqref{eq:ks-delta}), and the outgoing-wave condition, the resonance poles lie in the lower half of the complex-frequency plane and can be written as
\begin{equation}
\widetilde{\omega}_n
=
\Omega_n-i\gamma_n,
\qquad
\gamma_n>0,
\label{eq:complex_pole}
\end{equation}
where \(\Omega_n\) denotes the resonance angular frequency of the \(n\)-th cavity mode and \(\gamma_n\) characterizes its decay rate. In the vicinity of an isolated simple pole, the resonant contribution to a generic driven coefficient \(A_{.,\mathrm{reg}}\) (any of the four coefficients $A_{c,\mathrm{reg}}, A_{s,\mathrm{reg}}^{(1)}, A_{s,\mathrm{reg}}^{(2)}, A_{o,\mathrm{reg}}$
) of the regular-cavity solution can be expressed locally as
\begin{equation}
A_{.,\mathrm{reg}}(\omega)
\sim
\frac{1}
{\omega-\Omega_n+i\gamma_n}.
\label{eq:resonant_response}
\end{equation}
Therefore, for a real driving frequency \(\omega\), the denominator of the resonant term cannot vanish as long as \(\gamma_n>0\). Consequently, the finite-conductivity system may exhibit strong resonant enhancement, while the steady-state response at real frequencies remains finite.

As a quantitative illustration, we evaluate the complex-frequency poles using the full finite-thickness boundary matrix with
\begin{equation}
b=0.10\,\mathrm{m},
\qquad
a=0.102\,\mathrm{m},
\qquad
\sigma=5.8\times10^{7}\,\mathrm{S/m},
\label{eq:pole_parameters_geometry}
\end{equation}
with
\begin{equation}
\mu_s=\mu_0,
\qquad
\epsilon_s=\epsilon_0.
\label{eq:pole_parameters_material}
\end{equation}
The first 16 positive-frequency \(l=1,\;m=0\) electric-type cavity poles in the range \(1\text{--}24\,\mathrm{GHz}\) have negative imaginary parts (see Tab.~\ref{tab:resnances} in Appendix~\ref{app:resonance}), as expected for a passive lossy system.  Among them, the eighth cavity pole, which is closest to \(12\,\mathrm{GHz}\), is
\begin{equation}
\widetilde{\omega}_8
\simeq
7.5226\times10^{10}
-i\,2.2789\times10^{5}
\ \mathrm{s^{-1}}.
\label{eq:eighth_complex_pole}
\end{equation}
The corresponding resonance frequency is
\begin{equation}
\frac{\Omega_8}{2\pi}
\simeq
11.973\,\mathrm{GHz},
\label{eq:eighth_resonance_frequency}
\end{equation}
and the associated amplitude decay time is
\begin{equation}
\frac{1}{\gamma_8}
\simeq
4.39\,\mu\mathrm{s}.
\label{eq:eighth_decay_time}
\end{equation}
For the real driving frequency \(\omega=\Omega_8\), the full driven boundary-matrix equation yields the central-field enhancement factor
\begin{equation}
\frac{|\mathbf{E}_c(0)|}{|E_{0}|}
\simeq
2.2\times10^{5},
\label{eq:central_field_enhancement}
\end{equation}

The field $\mathbf E_c(0)$ is polarized along the $z$ direction. These results show that a finite-conductivity spherical shell can produce a pronounced but finite field enhancement in the vicinity of a cavity-mode resonance. Since the corresponding resonance poles remain below the real-frequency axis, finite dissipation prevents the real-frequency steady-state response from diverging.

\subsection{Central-Field Amplification Factor}
\label{sec:central_field_amplification}

\(E_{0}\) is the amplitude of the ordinary electric field
directly induced by the dark photon in the conducting layer and thus can be
used as the reference driving electric field. In the absence of a central
absorber, the field in the cavity is described by the regular radial
function \(j_1(k_0r)\). Taking the limit \(r\to0\) in
Eq.~\eqref{eq:finite_Ec_regular}, we obtain
\begin{equation}
\mathbf E_c(0)
=
\frac{2}{3}A_{c,\mathrm{reg}}\,\hat{\mathbf z}.
\label{eq:Q_center_field}
\end{equation}
Because the boundary-matching equations are linear, \(A_{c,\mathrm{reg}}\) is
proportional to \(E_{0}\). Similar to Ref.~\cite{Hong2014Tube}, we therefore define a central-field
amplification factor as
\begin{equation}
Q
\equiv
\frac{|\mathbf E_c(0)|}{|E_{0}|}
=
\frac{2}{3}
\left|
\frac{A_{c,\mathrm{reg}}}{E_{0}}
\right|.
\label{eq:Q_amplification_definition}
\end{equation}
This quantity characterizes the enhancement of the electric-field
amplitude at the center relative to the reference driving field induced by the dark photon field.

\begin{figure}[H]
    \centering
    \begin{minipage}[t]{0.47\textwidth}
        \vspace{0pt}
        \centering

        \includegraphics[
            width=\linewidth,
            height=0.22\textheight,
            keepaspectratio
        ]{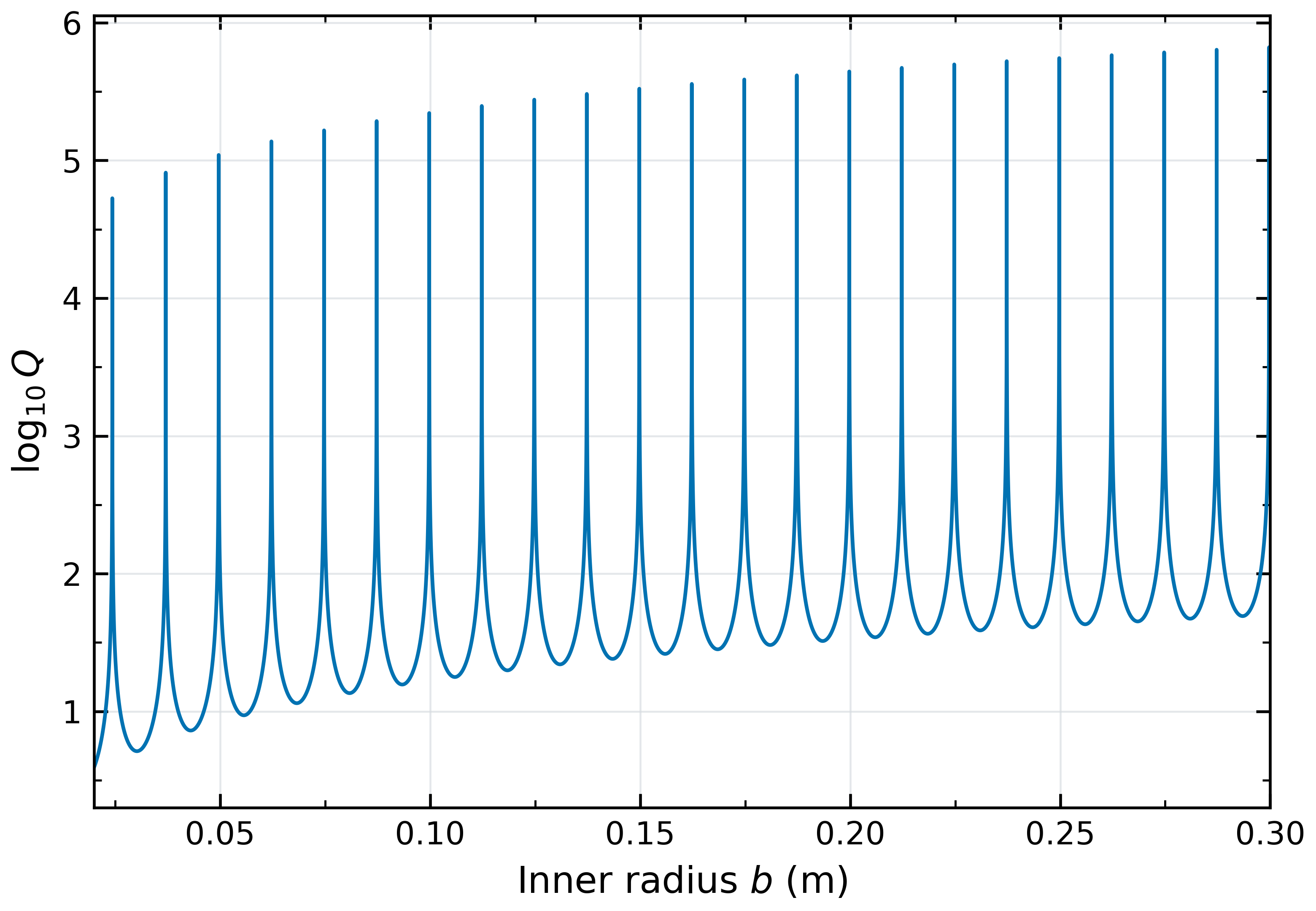}

        \caption{
        Central-field amplification factor as a function of the
        inner radius \(b\), for the parameters in
        Eq.~\eqref{eq:Q_radius_scan_parameters}.
        The blue solid curve is the full finite-conductivity
        boundary-matrix solution for a shell of thickness
        \(a-b=2\,\mathrm{mm}\), without a central absorber.
        The vertical axis is \(\log_{10}Q\).
        The peaks correspond to electric-dipole cavity modes of
        different radial orders.
        \label{fig:Q_radius_scan} }
    \end{minipage}
    \hfill
    \begin{minipage}[t]{0.47\textwidth}
        \vspace{0pt}
        \centering

        \includegraphics[
            width=\linewidth,
            height=0.22\textheight,
            keepaspectratio
        ]{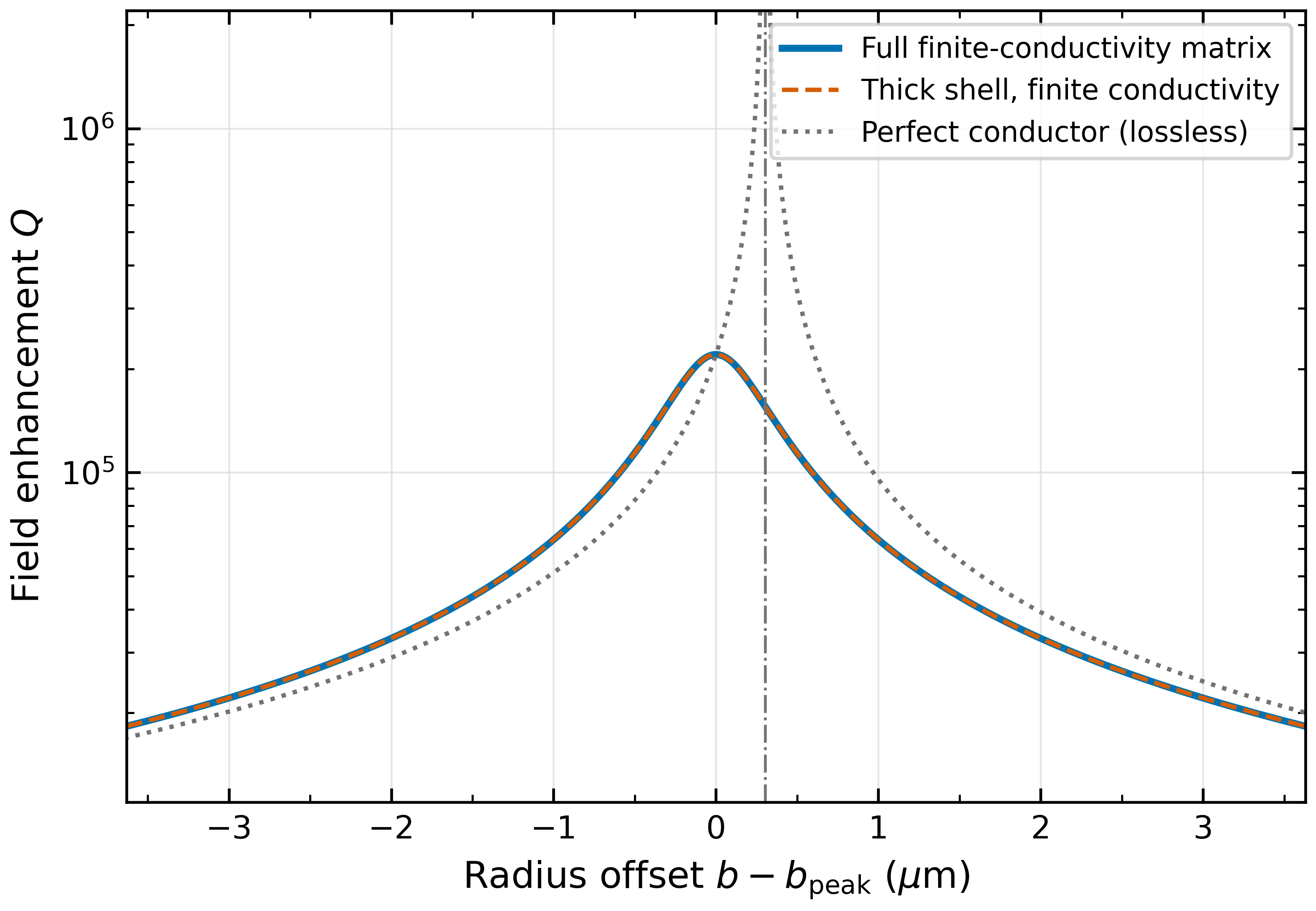}

        \caption{
          Comparison of the resonance near $12$\,GHz ($b_{\mathrm{peak}}\sim 0.10$\,m), with the same
        parameters as in Fig.~\ref{fig:Q_radius_scan}.
        The horizontal axis is
        \(\Delta b=b-b_{\mathrm{peak}}\), with
        \(b_{\mathrm{peak}}\) given in
        Eq.~\eqref{eq:Q_eighth_radius_peak}.
        The vertical axis shows \(Q\) on a logarithmic scale.
        The blue solid and orange dashed curves denote the full
        boundary-matrix solution and the finite-conductivity
        thick-shell approximation, respectively.
        The gray dotted curve is the ideal-conductor result,
        and the vertical line marks its pole.
        \label{fig:Q_resonance_detail}}
    \end{minipage}
\end{figure}

To examine the dependence on the cavity size, we consider the
parameters
\begin{equation}
\begin{aligned}
f &= 12\,\mathrm{GHz},
  & a-b &= 0.002\,\mathrm m,\\
\sigma &= 5.8\times10^7\,\mathrm{S/m},
& \mu_s &= \mu_0,\quad \epsilon_s=\epsilon_0,
\end{aligned}
\label{eq:Q_radius_scan_parameters}
\end{equation}
and vary the inner radius over
\(0.02\leq b\leq0.30\,\mathrm m\).
Fig.~\ref{fig:Q_radius_scan} shows the variation of $Q$ as a function of the inner radius of the shell $b$.
As $b$ varies, electric-dipole
cavity modes of different orders become resonant with the
fixed driving frequency, producing a series of sharp peaks.
There are 23 resonance peaks in the interval considered, and the
largest amplification factor is approximately \(6.62\times10^5\).
The peaks appear very narrow in the full-range plot because their
widths are much smaller than the range of radii displayed.

For a fixed shell thickness, the results depend only on the inner radius $b$ and are almost independent of the outer radius $a$, provided the shell thickness is much larger than the skin depth, i.e. $a-b\gg\delta$.
 For the parameters in
Eq.~\eqref{eq:Q_radius_scan_parameters}, the skin depth is
\begin{equation}
\delta
=
\sqrt{\frac{2}{\omega\mu_0\sigma}}
\simeq
0.603\,\mu\mathrm m,
\label{eq:Q_scan_skin_depth}
\end{equation}
which is much smaller than the shell thickness $a-b=2$\,mm.
Propagation across the conducting layer is therefore strongly
suppressed, so the coupling between the inner and outer boundaries
can be neglected, that is, the off-diagonal elements $-d_{s,b}^{(2)}$, $ -\dfrac{h_{s,b}^{(2)}}{\eta_s}$,  $d_{s,a}^{(1)}$, $ \dfrac{h_{s,a}^{(1)}}{\eta_s}$ in~\eqref{eq:M-reg} can be ignored. Retaining the finite wave impedance $\eta_s$ of the
conductor and keeping only the inner-boundary conditions then gives the thick-shell approximation
\begin{equation}
\left(
\frac{A_{c,\mathrm{reg}}}{E_{0}}
\right)_{\mathrm{thick}}
=
\left[
D^{(j)}(k_0b)
-
\frac{\eta_s}{\eta_0}
\frac{D^{(h)}_1(k_sb)}{h_1^{(1)}(k_sb)}
j_1(k_0b)
\right]^{-1}.
\label{eq:Q_thick_finite_conductivity}
\end{equation}
The full boundary-matrix result and the finite-conductivity thick-shell
approximation are nearly indistinguishable, as illustrated near a
single resonance in Fig.~\ref{fig:Q_resonance_detail}.
The agreement with the full matrix solution thus
supports the thick-shell approximation for the parameters
considered here.

As an example, Fig.~\ref{fig:Q_resonance_detail} compares the central-field
amplification factor $Q$ for the
finite-conductivity and the previous ideal thin-shell cases around $b=0.10$\,m.
For finite conductivity, the resonance peak occurs at
\begin{equation}
\begin{aligned}
b_{\mathrm{peak}}
&\simeq 0.099771893\,\mathrm m,\qquad \mathrm {with}\qquad
Q_{\mathrm{peak}}
&\simeq 2.203\times10^5.
\end{aligned}
\label{eq:Q_eighth_radius_peak}
\end{equation}
The full width at half maximum of \(Q^2\) is
\begin{equation}
\Delta b_{\mathrm{FWHM}}^{(Q^2)}
\simeq
0.605\,\mu\mathrm m.
\label{eq:Q_eighth_radius_width}
\end{equation}
At the resonance peak, the maximum electric-field amplitude is about $7.27\times 10^{-4}$ V/m. For comparison with the sensitivity of the Rydberg-atom-based detector, the central electric-field amplitude decreases to \(10^{-6}\,\mathrm{V/m}\) at radius offsets \(b-b_{\mathrm{peak}}\approx\pm0.22\,\mathrm{mm}\).

In the ideal-conductor limit, the inner-boundary solution reduces to
\begin{equation}
\left(
\frac{A_{c,\mathrm{reg}}}{E_{0}}
\right)_{\mathrm{ideal}}
=
\frac{1}{D^{(j)}(k_0b)}.
\label{eq:Q_ideal_conductor_coefficient}
\end{equation}
The driven response therefore formally diverges when
\(D^{(j)}(k_0b)=0\).
For the mode shown in Fig.~\ref{fig:Q_resonance_detail}, the
corresponding ideal-conductor radius is
\begin{equation}
b_{\mathrm{ideal}}
\simeq
0.099772195\,\mathrm m,
\label{eq:Q_eighth_ideal_radius}
\end{equation}
which is approximately \(0.303\,\mu\mathrm m\) larger than the
finite-conductivity peak radius.
Finite conductivity gives a resonance with finite amplitude and
width, together with a shift in its position.

\begin{figure}[H]
    \centering
    \includegraphics[width=0.62\textwidth]{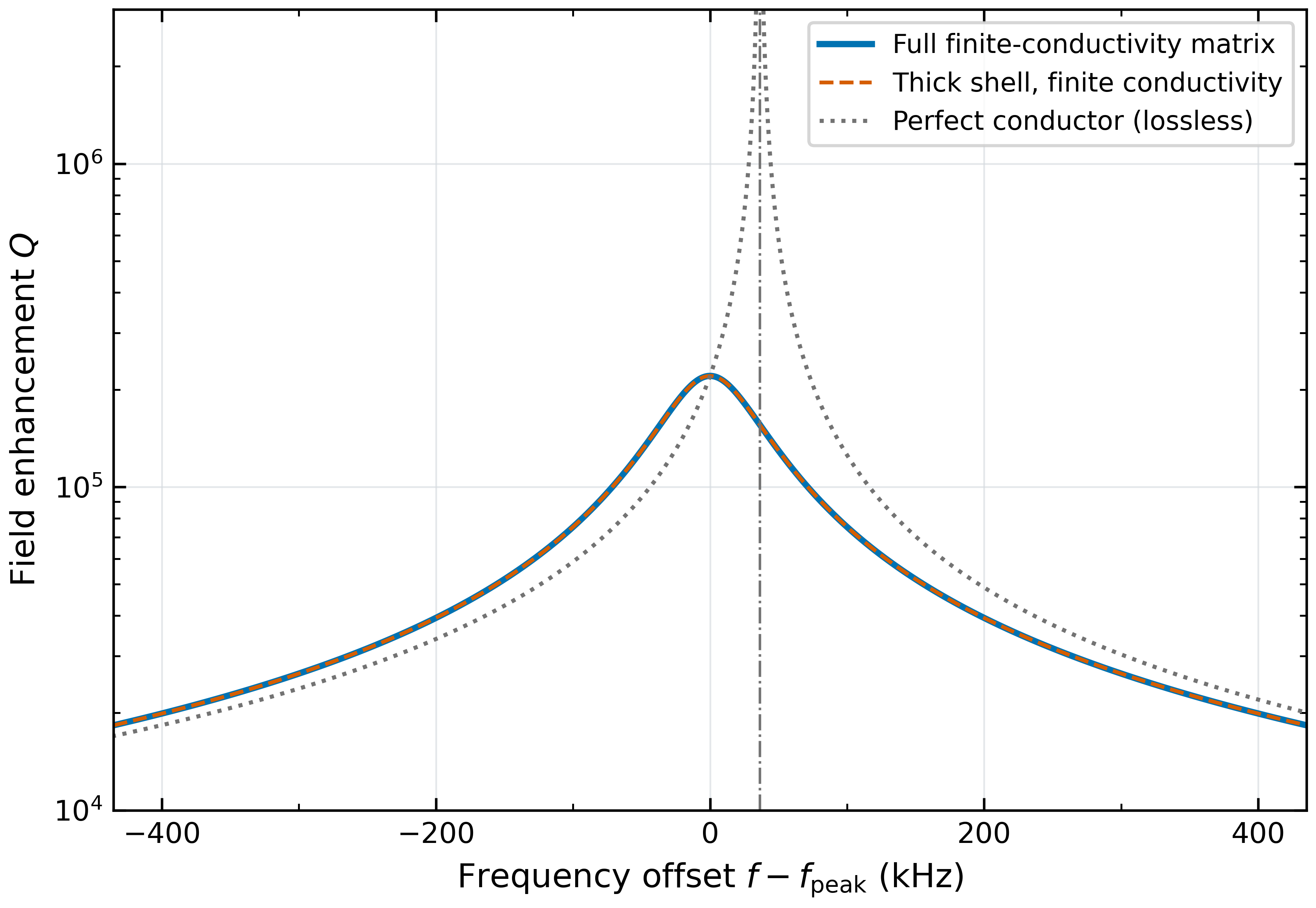}
    \begingroup
    \caption{Central-field amplification near the $12$\,GHz resonance
    at fixed \(b=0.10\,\mathrm m\), for a copper shell of thickness
    \(a-b=2\,\mathrm{mm}\) and conductivity
    \(\sigma=5.8\times10^7\,\mathrm{S/m}\), without a central absorber.
    The horizontal axis is \(\Delta f=f-f_{\mathrm{peak}}\), with
    \(f_{\mathrm{peak}}\) given in
    Eq.~\eqref{eq:Q_eighth_frequency_peak}; the vertical axis shows
    \(Q\) on a logarithmic scale.
    The blue solid and orange dashed curves denote the full
    boundary-matrix solution and the finite-conductivity thick-shell
    approximation, respectively. The gray dotted curve is the
    ideal-conductor result, and the vertical dash-dotted line marks
    its resonant point.}
    \label{fig:Q_frequency_resonance_detail}
    \endgroup
\end{figure}

The frequency dependence of the central-field amplification $Q$ is more directly relevant.
For \(b=0.10\,\mathrm m\), with the same shell thickness and material
parameters as in Eq.~\eqref{eq:Q_radius_scan_parameters},
Fig.~\ref{fig:Q_frequency_resonance_detail} displays the frequency dependence of $Q$
around the resonance near $12$\,GHz.
The numerical solution of the full boundary-matrix equations at the resonance gives
\begin{equation}
\begin{aligned}
f_{\mathrm{peak}}&\simeq11.972627145\,\mathrm{GHz}, \qquad
Q_{\mathrm{peak}}\simeq2.206\times10^5.
\end{aligned}
\label{eq:Q_eighth_frequency_peak}
\end{equation}
At this resonance, the central electric-field amplitude reaches approximately $7.28\times 10^{-4}$ V/m.
The full width at half maximum of \(Q^2\), equivalently that of the
square of the central-field amplitude at fixed \(|E_{0}|\), is
\begin{equation}
\Delta f_{\mathrm{FWHM}}^{(Q^2)}\simeq72.54\,\mathrm{kHz}.
\label{eq:Q_eighth_frequency_width}
\end{equation}
So, the peak is very sharp: $Q$ drops substantially even tens of MHz away from the peak.
At exactly $12$\,GHz, it drops to \(|\mathbf E_c(0)|\simeq9.67\times10^{-7}\,\mathrm{V/m}\),
corresponding to \(Q\simeq2.93\times10^{2}\).
For dark-photon near 12GHz, the $\Delta f_{\mathrm{FWHM}}^{(Q^2)}$ is much larger than the dark matter bandwidth which is about 12kHz. Thus, the previous narrow band assumption above Eq.~\eqref{eq:dp-energy-normalization} is justified.
The full matrix result and the finite-conductivity thick-shell approximation
using Eq.~\eqref{eq:Q_thick_finite_conductivity} again nearly coincide as shown
in Fig.~\ref{fig:Q_frequency_resonance_detail}. The ideal-conductor pole is
located at \(f_{\mathrm{ideal}}\simeq11.972663416\,\mathrm{GHz}\),
or \(\Delta f\simeq+36.27\,\mathrm{kHz}\) on this plot.
Thus, the frequency scan exhibits the finite peak height, finite
linewidth, and displacement from the ideal pole that also appear
in the radius scan, while the shell geometry is held fixed.

\begin{figure}[H]
    \centering
    \begin{minipage}[t]{0.47\textwidth}
        \vspace{0pt}
        \centering

        \parbox[c][0.22\textheight][c]{\linewidth}{
            \centering
            \includegraphics[
                width=\linewidth,
                height=0.22\textheight,
                keepaspectratio
            ]{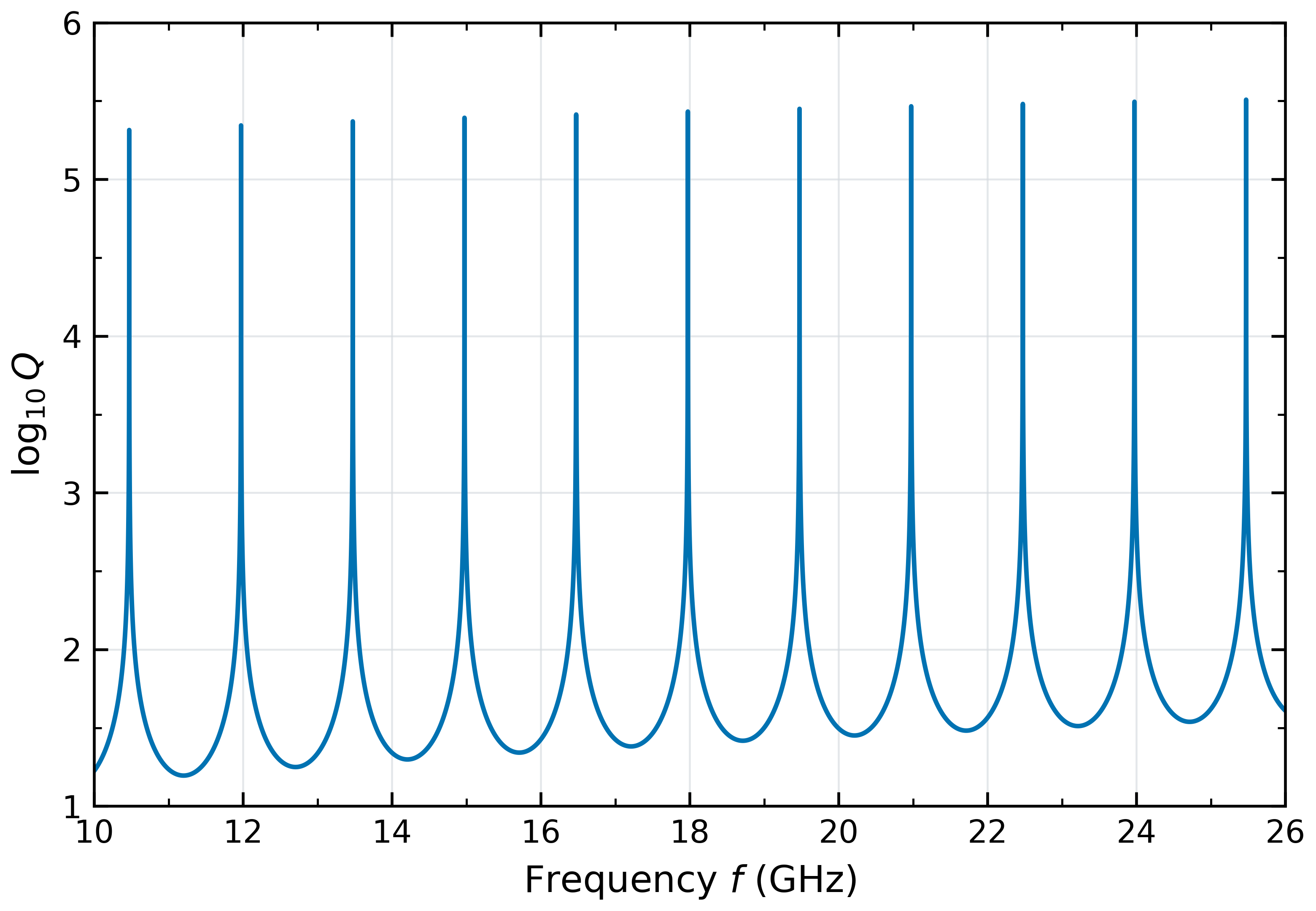}
        }

        \caption{
        Central-field amplification factor \(Q\) over
        \(10\text{--}26\,\mathrm{GHz}\) for
        \(b=0.10\,\mathrm{m}\), without a central absorber.
        The shell thickness and material parameters are given
        in Eq.~\eqref{eq:Q_radius_scan_parameters}.
        The blue solid curve is the full finite-conductivity
        boundary-matrix solution for \(a-b=2\,\mathrm{mm}\).
        The vertical axis is \(\log_{10}Q\).
        \label{fig:Q_frequency_scan_b01}
      }
    \end{minipage}
    \hfill
    \begin{minipage}[t]{0.47\textwidth}
        \vspace{0pt}
        \centering

        \parbox[c][0.22\textheight][c]{\linewidth}{
            \centering
            \includegraphics[
                width=\linewidth,
                height=0.22\textheight,
                keepaspectratio
                ]{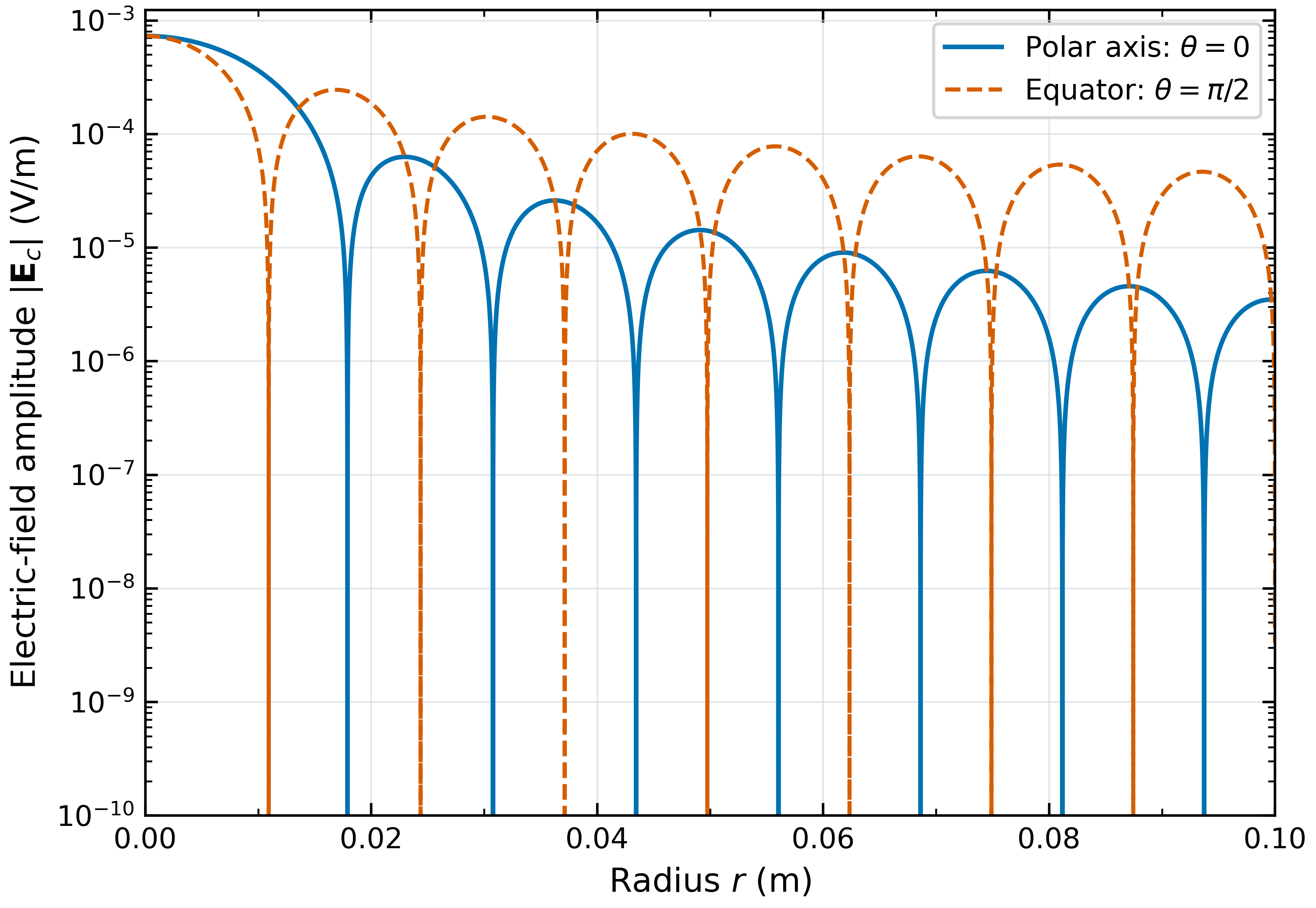}%
        }

        \caption{
        Radial electric-field amplitude for the same shell as
        in Fig.~\ref{fig:Q_frequency_scan_b01}, at
        the peak frequency~\eqref{eq:Q_eighth_frequency_peak} with
        \(|E_{0}|=3.3\times10^{-9}\,\mathrm{V/m}\).
        The blue solid and orange dashed curves show the full
        boundary-matrix solution along \(\theta=0\) and
        \(\theta=\pi/2\), respectively.
        The vertical axis shows \(|\mathbf E_c|\) in
        \(\mathrm{V/m}\) on a logarithmic scale.
        Values below the lower plotting limit of
        \(10^{-10}\,\mathrm{V/m}\) near the nodes are not displayed.
        \label{fig:Ec_radial_b01_resonance} }
    \end{minipage}
\end{figure}

We now extend the frequency scan to a wider interval and
examine the radial field profiles, retaining \(b=0.10\,\mathrm{m}\)
and the shell thickness and material parameters in
Eq.~\eqref{eq:Q_radius_scan_parameters}.
Fig.~\ref{fig:Q_frequency_scan_b01} shows the central-field
amplification factor defined in
Eq.~\eqref{eq:Q_amplification_definition} over
\(10\text{--}26\,\mathrm{GHz}\).
The eleven resolved peaks correspond to electric-dipole cavity
resonances of different radial orders, with a maximum
amplification of approximately \(3.22\times10^{5}\).
Fig.~\ref{fig:Q_frequency_scan_b01}
shows that the peak field amplitude does not decrease for higher-order resonances but increases slightly.

Fig.~\ref{fig:Ec_radial_b01_resonance} shows the radial profile of the electric-field
amplitude at the peak frequency~\eqref{eq:Q_eighth_frequency_peak}, calculated from the full
boundary-matrix solution along the polar axis
\(\theta=0\) and the equatorial direction \(\theta=\pi/2\).
From Eq.~\eqref{eq:finite_Ec_regular}, the two profiles can be expressed as
\begin{equation}
\begin{aligned}
\left|\mathbf E_c(r,0)\right|
&=
2|A_{c,\mathrm{reg}}|
\left|\frac{j_1(k_0r)}{k_0r}\right|,
\\
\left|\mathbf E_c(r,\pi/2)\right|
&=
|A_{c,\mathrm{reg}}|\left|D^{(j)}(k_0r)\right|,
\qquad 0<r\leq b.
\end{aligned}
\label{eq:Ec_radial_profiles_b01}
\end{equation}
Their different node positions and radial envelopes reflect
the vector structure of the regular electric-dipole standing
wave. Both profiles approach the same finite central value,
consistent with Eq.~\eqref{eq:Q_center_field}.
For \(|E_{0}|=3.3\times10^{-9}\,\mathrm{V/m}\), this value is
\(|\mathbf E_c(0)|\simeq7.28\times10^{-4}\,\mathrm{V/m}\).
For the equatorial profile, even the outermost local maximum exceeds \(10^{-5}\,\mathrm{V/m}\), reaching approximately \(4.64\times10^{-5}\,\mathrm{V/m}\). The polar profile has a more rapidly decreasing radial envelope, with an outermost local maximum of approximately \(3.48\times10^{-6}\,\mathrm{V/m}\). The electric-field amplitudes at all these local maxima lie within the sensitivity reach of Rydberg-atom-based microwave detectors, which have an electric-field sensitivity of about $10^{-6}\rm V/(m~Hz^{1/2})$.

\section{Finite-Conductivity Solution with a Central Absorber}
\label{sec:finite_absorbing}

\subsection{Ingoing Mode in the Inner Region}
\label{sect:Boundary-M}
In the previous section, \(j_1(k_0r)\) was chosen in region \(c\) to ensure regularity at the center, giving a standing-wave solution in the cavity. To describe the case in which a central absorber is present, the inner cavity should instead contain an ingoing spherical wave propagating toward the center. With the time factor \(e^{-i\omega t}\) adopted here, the ingoing wave corresponds to the spherical Hankel function \(h_1^{(2)}(k_0r)\). Since \(h_1^{(2)}(k_0r)\) diverges at \(r=0\), the ideal absorber cannot be regarded as strictly pointlike but must have a finite size. The following inner-cavity solution applies for \(R_d<r<b\), where \(R_d\) denotes the effective radius of the absorber. For this model, the radial function inside the cavity in Eqs.~\eqref{eq:finite_Ec_regular} and~\eqref{eq:finite_Hc_regular} changes from \(j_1(k_0r)\) to \(h_1^{(2)}(k_0r)\). Thus the field in region \(c\) is
\begin{equation}
\label{eq:finite_Ec_absorbing}
  \mathbf E_c = A_{c,\mathrm{abs}} \left[ \frac{2h_1^{(2)}(k_0r)}{k_0r}\cos\theta\,\hat{\mathbf r} - D^{(h)}_2(k_0r)\sin\theta\,\hat{\boldsymbol\theta} \right],
\quad \mathbf H_c = -\frac{iA_{c,\mathrm{abs}}}{\eta_0} h_1^{(2)}(k_0r)\sin\theta\,\hat{\boldsymbol\phi}.
\end{equation}
The expansions in the conducting layer \(s\) and the exterior region \(o\) retain the functional forms of Eqs.~\eqref{eq:Es}--\eqref{eq:Ho},
with the corresponding coefficients replaced by \(A_{s,\mathrm{abs}}^{(1)}\), \(A_{s,\mathrm{abs}}^{(2)}\), and \(A_{o,\mathrm{abs}}\). Together with \(A_{c,\mathrm{abs}}\), these coefficients are determined by the absorbing-model boundary matrix below.

As in the previous section, we introduce the following inner-cavity boundary values:
 \begin{equation} h_{c,b}^{(2)}=h_1^{(2)}(k_0b), \qquad d_{c,b}^{(2)}=D^{(h)}_2(k_0b), \end{equation}
 which replace the $j_{c,b}$ and $d_{c,b}$ in~\eqref{eq:M-reg}.
 The boundary values in the conducting layer and exterior region are the same as those defined in the previous section. The four boundary conditions can therefore still be written as
 \begin{equation} \mathbf M_{\mathrm{abs}} \begin{pmatrix} A_{c,\mathrm{abs}}\\ A_{s,\mathrm{abs}}^{(1)}\\ A_{s,\mathrm{abs}}^{(2)}\\ A_{o,\mathrm{abs}} \end{pmatrix} = \begin{pmatrix} E_{0}\\ 0\\ -E_{0}\\ 0 \end{pmatrix}, \end{equation}
where
\begin{equation} \mathbf M_{\mathrm{abs}}= \begin{pmatrix} d_{c,b}^{(2)} & -d_{s,b}^{(1)} & -d_{s,b}^{(2)} & 0 \\ \dfrac{h_{c,b}^{(2)}}{\eta_0} & -\dfrac{h_{s,b}^{(1)}}{\eta_s} & -\dfrac{h_{s,b}^{(2)}}{\eta_s} & 0 \\ 0 & d_{s,a}^{(1)} & d_{s,a}^{(2)} & -d_{o,a} \\ 0 & \dfrac{h_{s,a}^{(1)}}{\eta_s} & \dfrac{h_{s,a}^{(2)}}{\eta_s} & -\dfrac{h_{o,a}}{\eta_0} \end{pmatrix}. \end{equation}
 Therefore, in the presence of a central absorber, the four mode coefficients are
 \begin{equation} \begin{pmatrix} A_{c,\mathrm{abs}}\\ A_{s,\mathrm{abs}}^{(1)}\\ A_{s,\mathrm{abs}}^{(2)}\\ A_{o,\mathrm{abs}} \end{pmatrix} = \mathbf M_{\mathrm{abs}}^{-1} \begin{pmatrix} E_{0}\\ 0\\ -E_{0}\\ 0 \end{pmatrix}. \label{eq:abs-solution}\end{equation}

 \subsection{Absorbed-Power Expression}
 \label{sect:Absorbed-Power}
Under the ideal matching assumption, the power incident on the central absorber is entirely absorbed. Following the procedure in Sec.~\ref{sec:ideal_absorbing_power}, this power is given by
  \begin{equation}
\label{eq:Pin_prime_exact}
P'_{\rm in}
=
\frac{4\pi}{3\eta_0 k_0^2}
|A_{c,\mathrm{abs}}|^2 .
 \end{equation}

\begin{figure}[H]
    \centering
    \begin{minipage}[t]{0.47\textwidth}
        \vspace{0pt}
        \centering
        \makebox[\linewidth][c]{\includegraphics[width=\linewidth,height=0.22\textheight,keepaspectratio]{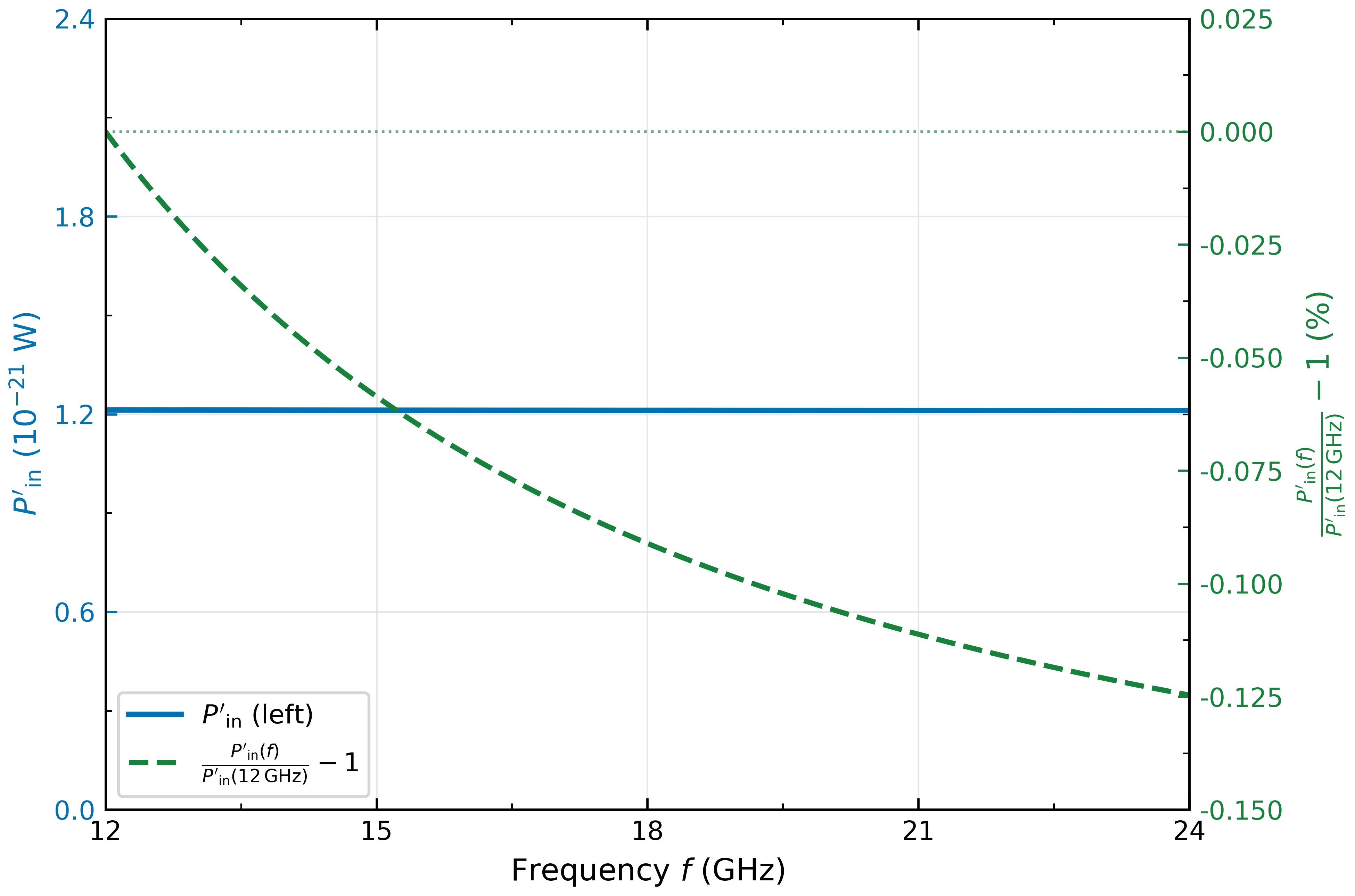}}
        \tiny
        \caption{Power \(P'_{\rm in}\) incident on the perfectly matched central absorber as a function of frequency \(f\), for \(b=0.10\,\mathrm{m}\), \(a-b=2\,\mathrm{mm}\), and \(|E_{0}|=3.3\times10^{-9}\,\mathrm{V/m}\). The blue solid curve shows the power obtained from the full boundary-matrix solution on the left axis, in units of \(10^{-21}\,\mathrm W\). The green dashed curve gives \(P'_{\rm in}(f)/P'_{\rm in}(12\,\mathrm{GHz})-1\), expressed as a percentage on the right axis; the green dotted line marks zero change. Both curves describe the same calculated power.
        \label{fig:Pin_vs_f}}
    \end{minipage}
    \hfill
    \begin{minipage}[t]{0.47\textwidth}
        \vspace{0pt}
        \centering
        \makebox[\linewidth][c]{\includegraphics[width=\linewidth,height=0.22\textheight,keepaspectratio]{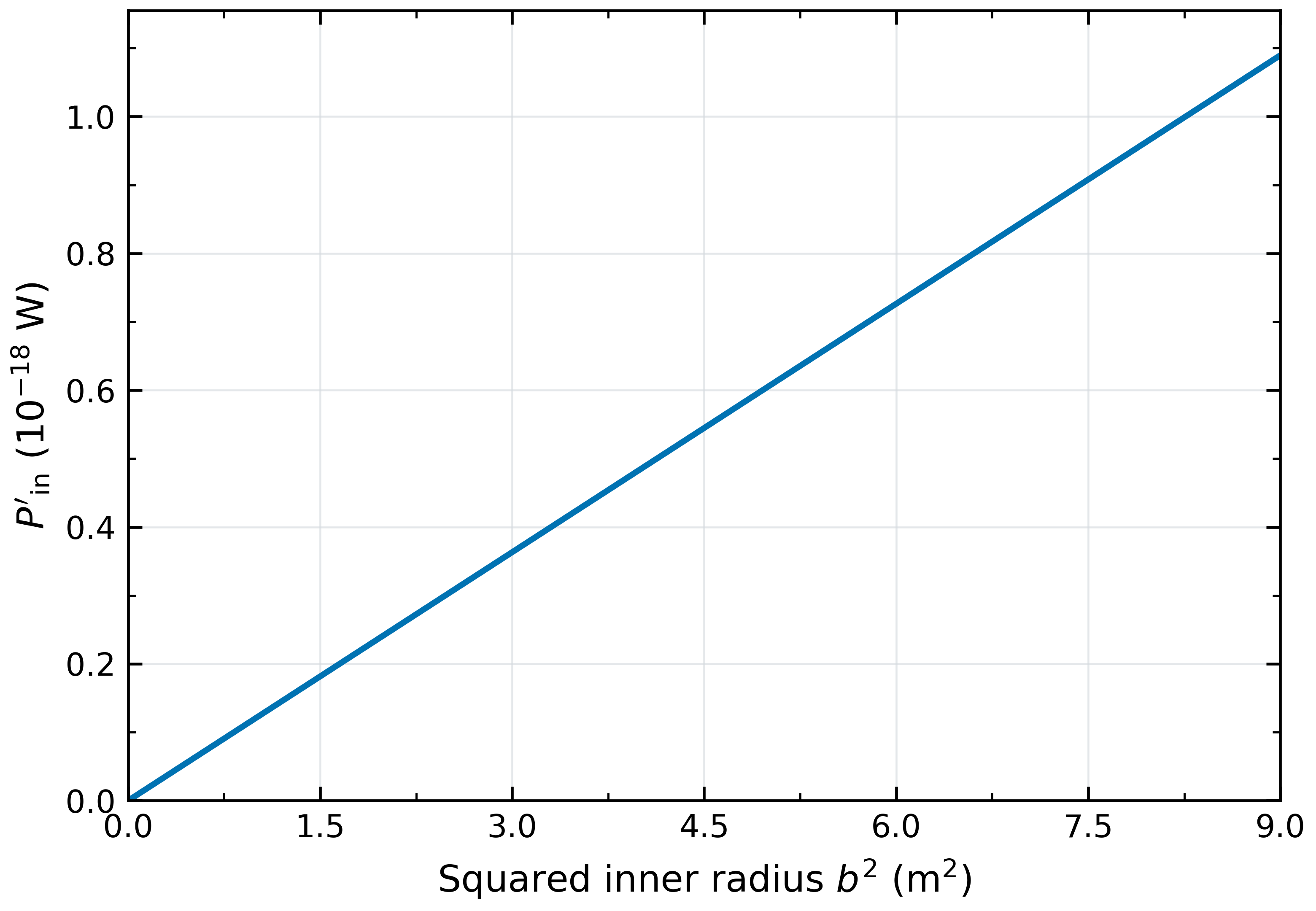}}
        \tiny
        \caption{Power \(P'_{\rm in}\) incident on the perfectly matched central absorber as a function of the square of the inner radius \(b^2\), for \(f=12\,\mathrm{GHz}\), \(a-b=2\,\mathrm{mm}\), and \(|E_{0}|=3.3\times10^{-9}\,\mathrm{V/m}\). The inner radius spans \(0.10\)--\(3.0\,\mathrm m\). The blue solid curve shows the power obtained from the full boundary-matrix solution. Both axes are linear, with power in units of \(10^{-18}\,\mathrm W\); the nearly linear dependence on \(b^2\) illustrates the surface-area scaling under the assumed spatially uniform drive.
        \label{fig:Pin_vs_b}}
    \end{minipage}
\end{figure}

 The dependence of the power on the inner radius \(b\) and frequency \(f\), computed numerically, is shown in Figs.~\ref{fig:Pin_vs_f} and~\ref{fig:Pin_vs_b}.

Fig.~\ref{fig:Pin_vs_b} shows that the absorbed power is approximately linear in \(b^2\), indicating that it scales with the inner surface area of the shell. Fig.~\ref{fig:Pin_vs_f} shows that the power is nearly independent of frequency: it decreases by only about \(0.125\%\) from \(12\) to \(24\,\mathrm{GHz}\). The right axis resolves this small relative change, which is barely visible on the left power axis.

\subsection{Radial Electric-Field Distribution}
\label{sec:absorber_radial_field}

\begin{figure}[H]
    \centering
    \includegraphics[width=0.72\textwidth]{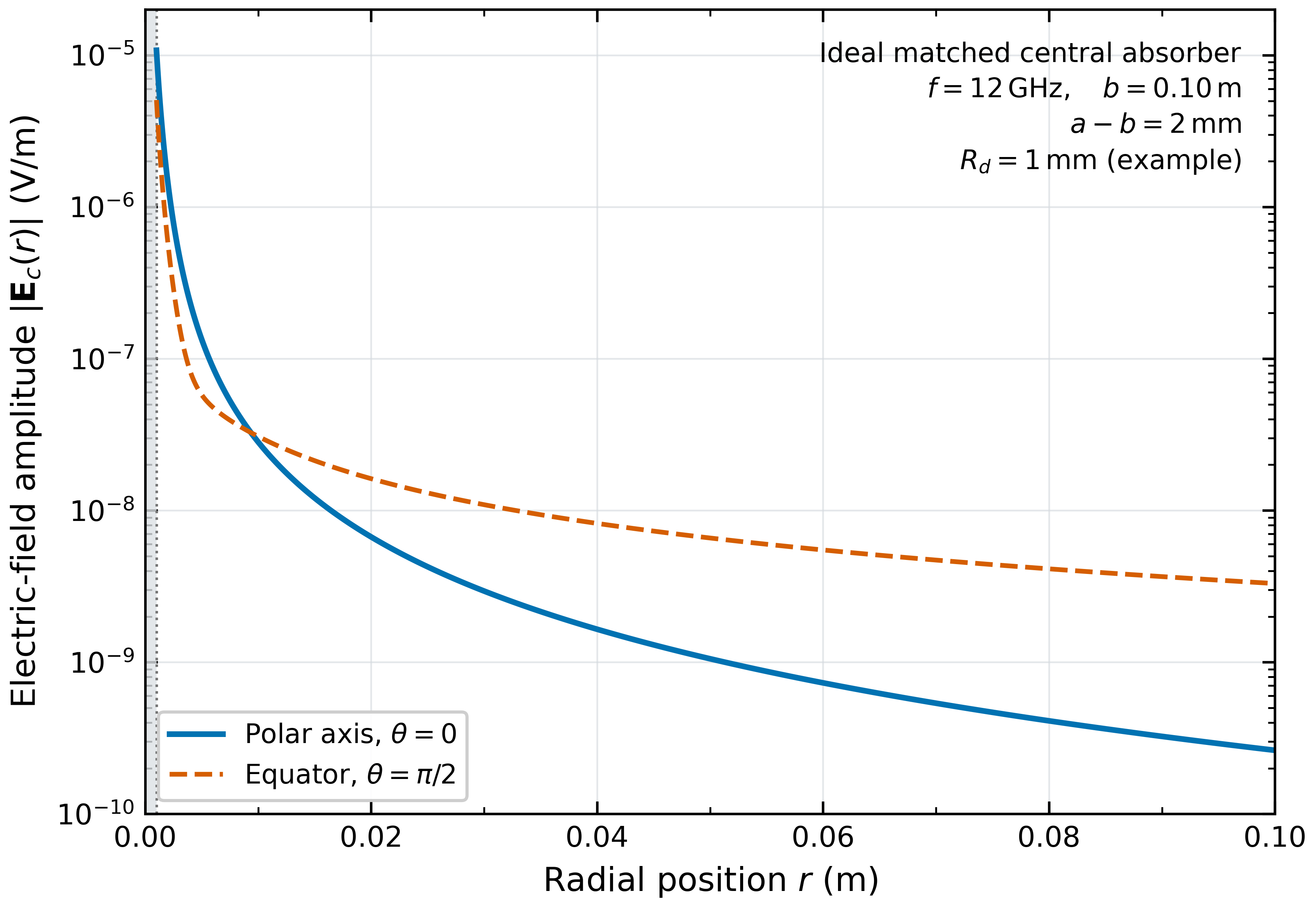}
    \caption{Radial profiles of the electric-field amplitude outside
    an ideal central absorber at \(f=12\,\mathrm{GHz}\), for
    \(b=0.10\,\mathrm m\), \(a-b=2\,\mathrm{mm}\), and
    \(|E_{0}|=3.3\times10^{-9}\,\mathrm{V/m}\).
    The copper parameters are those in
    Eq.~\eqref{eq:Q_radius_scan_parameters}.
    The blue solid and orange dashed curves represent the full
    finite-conductivity boundary-matrix solution along the polar
    axis \(\theta=0\) and the equator \(\theta=\pi/2\), respectively.
    The vertical axis is logarithmic.
    The illustrative absorber boundary at radius \(R_d=1\,\mathrm{mm}\) delimits the region of the vacuum
    solution; the shaded region denotes the absorber interior. The electric-field values at the absorber boundary are understood
    as the limits taken from the vacuum side.}
    \label{fig:Ec_radial_with_absorber}
\end{figure}

To complement the absorbed-power results, we also examine the spatial
distribution of the field in the vacuum region around the absorber.
Fig.~\ref{fig:Ec_radial_with_absorber} shows the polar and equatorial
profiles of the electric field at \(f=12\,\mathrm{GHz}\), using the same shell geometry and
driving amplitude as the hollow-cavity result in
Fig.~\ref{fig:Ec_radial_b01_resonance}.
An illustrative absorber radius \(R_d=1\,\mathrm{mm}\) is chosen to
truncate the domain \(R_d<r<b\); the electric fields at the $r=R_d$ endpoint shown in the figure are
understood as the limit taken from the vacuum side. Under the ideal absorbing boundary condition, \(R_d\)
sets this inner cutoff but does not enter the matrix that determines
\(A_{c,\mathrm{abs}}\). Changing \(R_d\) while keeping the ideal absorbing condition therefore
leaves the field unchanged in the overlapping region.

Unlike the standing-wave field profiles in the previous hollow-cavity case, with the ideal central absorber considered here, the total field in the surrounding vacuum region is described by a purely ingoing \(h_1^{(2)}(k_0r)\) mode, with no outgoing spherical-wave component. Both radial field-amplitude profiles along the polar axis ($\theta=0$) and in the equatorial plane ($\theta=\pi/2$) shown in Fig.~\ref{fig:Ec_radial_with_absorber} are free of nodes, and increase monotonically as \(r\) decreases toward the absorber. Although the electric field in Fig.~\ref{fig:Ec_radial_with_absorber} is the modulus of the total field, it also equals the $z$ component of the electric field amplitude along both plotted profiles, \(|\mathbf E_c|=|E_{c,z}|\), because from Eq.~\eqref{eq:finite_Ec_absorbing}, one has \(E_\phi=0\), $E_\theta=0$ on the polar axis, and \(E_r=0\) on the equatorial plane.

Although the local electric-field amplitude grows toward the absorber, the net inward power through any concentric spherical surface remains constant. In the lossless vacuum region \(R_d<r<b\), energy-momentum conservation requires the time-averaged inward Poynting flux integrated over any such surface to be independent of its radius \(r\). This integrated flux equals the power absorbed by the ideal  central absorber and is given by Eq.~\eqref{eq:Pin_prime_exact}. With the parameters used in Fig.~\ref{fig:Ec_radial_with_absorber}, the absorbed power is \(P'_{\rm in}\simeq1.213\times10^{-21}\,\mathrm W\).

\subsection{Comparison with the High-Frequency Ideal-Shell Result}
\label{sec:absorbed_power_comparison}

\begin{figure}[H]
    \centering
    \includegraphics[width=0.82\textwidth]{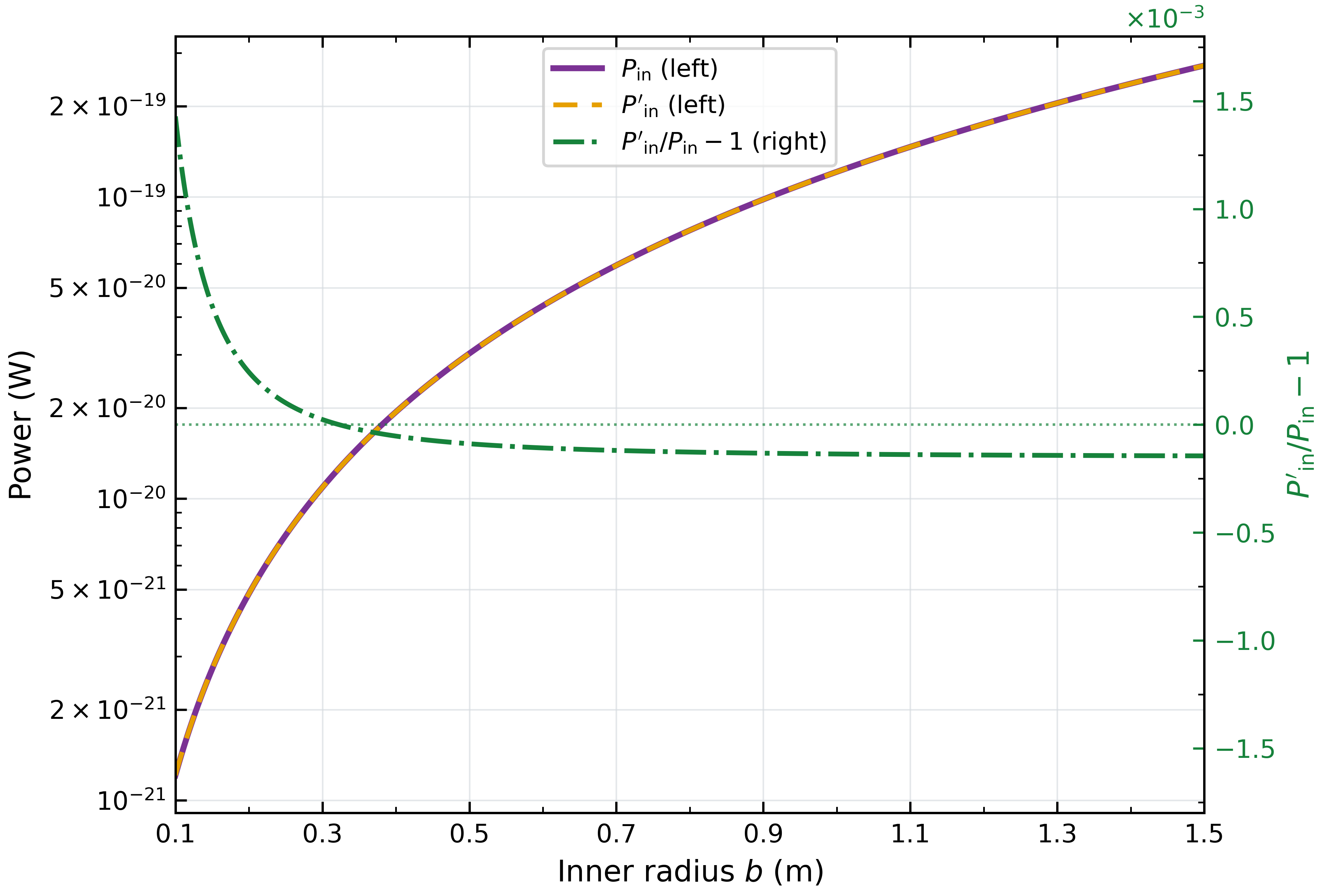}
    \caption{High-frequency approximate power \(P_{\rm in}\) from Sec.~\ref{sec:ideal_absorbing_power}, finite-conductivity power solution \(P'_{\rm in}\) from Sec.~\ref{sect:Absorbed-Power}, and relative deviation \(P'_{\rm in}/P_{\rm in}-1\) as functions of the inner radius \(b\), for \(f=12~\mathrm{GHz}\), \(a-b=2\,\mathrm{mm}\), and \(|E_{0}|=3.3\times10^{-9}\,\mathrm{V/m}\). The purple solid and orange dashed curves show \(P_{\rm in}\) and \(P'_{\rm in}\), respectively, on the logarithmic left axis. Here \(P_{\rm in}=4\pi b^2|E_{0}|^2/(3\eta_0)\) is the high-frequency area approximation. The green dash-dotted curve shows the dimensionless relative deviation on the linear right axis, whose tick labels carry a factor of \(10^{-3}\); the green dotted line marks zero deviation.
    \label{fig:Pin_Pinprime_ratio_b_12GHz}}
\end{figure}

To assess the accuracy of the ideal-shell estimate, we compare the absorbed power \(P'_{\mathrm{in}}\) of Eq.~\eqref{eq:Pin_prime_exact} for a finite-conductivity shell with the high-frequency approximation \(P_{\mathrm{in}}\) of Eq.~\eqref{eq:Pin_high_frequency} for the ideal shell. The latter follows from \(F(k_0b)\simeq1\) and is independent of frequency at fixed driving-field amplitude. Fig.~\ref{fig:Pin_Pinprime_ratio_b_12GHz} compares the two powers and their relative deviation at \(f=12\,\mathrm{GHz}\), over the inner-radius range \(b=0.1\)--\(1.5\,\mathrm m\), for a shell thickness of \(2\,\mathrm{mm}\).
Fig.~\ref{fig:Pin_Pinprime_ratio_b_12GHz} shows close agreement throughout the plotted range, with the smallest absolute relative deviation near \(b=0.32\,\mathrm m\) for the chosen parameters. The residual difference includes both the spherical correction neglected in the high-frequency approximation and the finite-conductivity boundary response, so Eq.~\eqref{eq:Pin_high_frequency} provides a convenient estimate of the absorbed power within this regime.

\section{Discussions}
\label{sec:power}

\subsection{Correction to the Inner-Surface Boundary Field from a Finite-Conductivity Copper Shell}
In the ideal-shell model of Sec.~\ref{sec:ideal_shell}, the shell is treated as a zero-thickness ideal conductor, so according to the ideal-conductor boundary condition the tangential electric field at the inner surface is taken directly to be
\begin{equation}
E_{\theta}^{\rm ideal}(b,\theta)=-E_{0}\sin\theta.
\label{eq:ideal_inner_boundary_field}
\end{equation}

For a copper shell with finite conductivity \(\sigma\), finite thickness \(a-b\), and an ideal central absorber, the tangential electric field at the inner surface obtained from the \(\mathbf M_{\mathrm{abs}}\) solution in Sec.~\ref{sect:Boundary-M} is
\begin{equation}
\tilde E_{c,\theta}(b,\theta) = -\mathcal R_{b,\mathrm{abs}} E_{0}\sin\theta,
\end{equation}
where the dimensionless ratio $\mathcal R_{b,\mathrm{abs}}$ is defined as
\begin{equation}
\label{eq:Rb_definition}
\mathcal R_{b,\mathrm{abs}} = \frac{\tilde E_{c,\theta}(b,\theta)}{-E_{0}\sin\theta} = \frac{A_{c,\mathrm{abs}} D^{(h)}_2(k_0 b)}{E_{0}}.
\end{equation}
The ratio \(\mathcal R_{b,\mathrm{abs}}\) compares the inner-surface tangential field of the finite-conductivity shell with the ideal-shell boundary field.
\begin{figure}[H]
    \centering
    \includegraphics[width=0.82\textwidth]{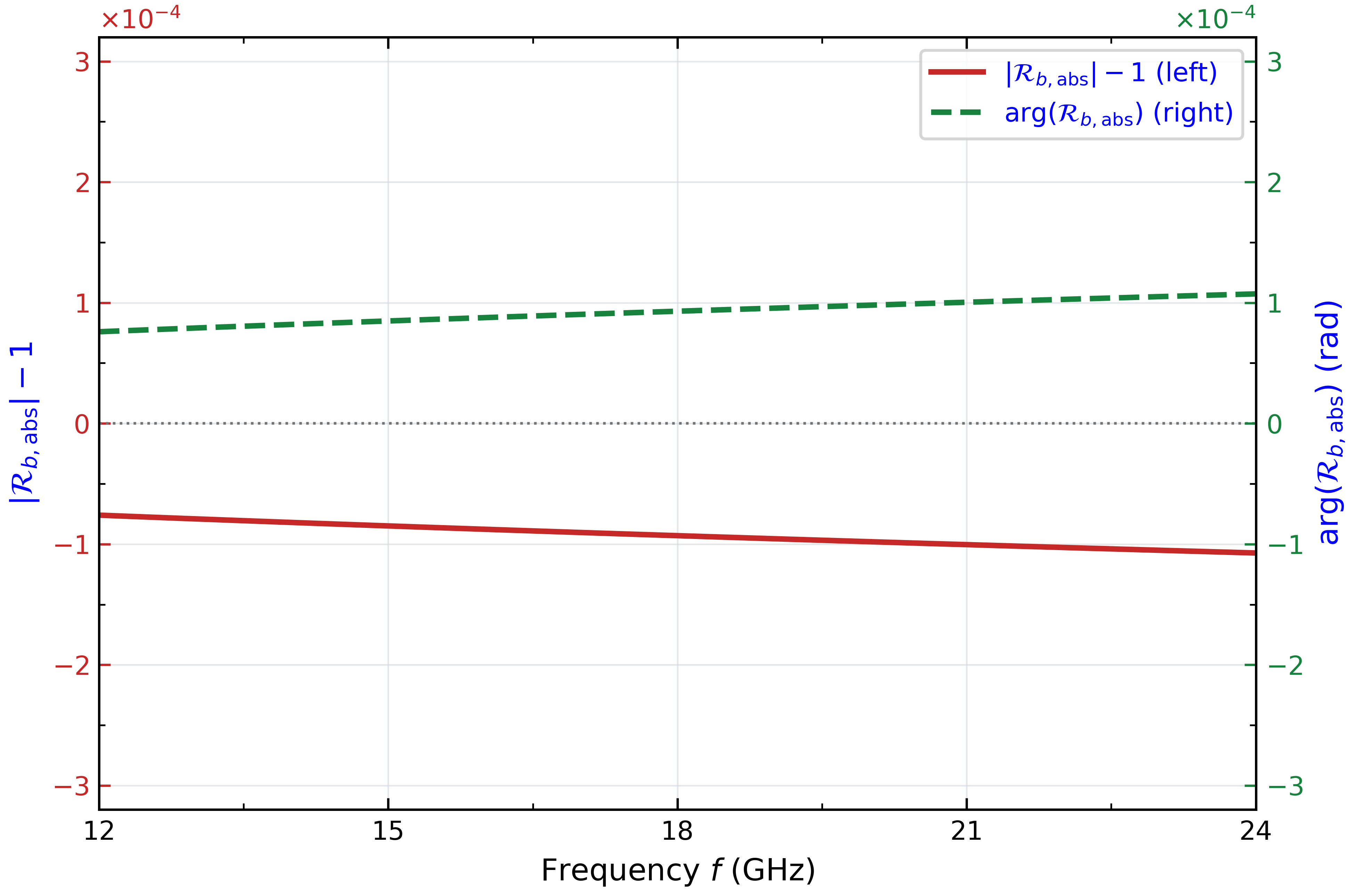}
    \caption{Deviation of the inner-surface tangential electric field from the ideal boundary condition for a finite-thickness, finite-conductivity shell with a perfectly matched central absorber. The red solid curve shows the dimensionless amplitude deviation \(|\mathcal R_{b,\mathrm{abs}}|-1\) on the left axis, and the green dashed curve shows the phase deviation \(\arg(\mathcal R_{b,\mathrm{abs}})\), in radians, on the right axis. Both axes carry a factor of \(10^{-4}\); the horizontal dotted line marks zero deviation. The parameters are \(b=0.10~\mathrm{m}\), \(a=0.102~\mathrm{m}\) (shell thickness \(2\,\mathrm{mm}\)), and \(f=12\)--\(24~\mathrm{GHz}\). \label{fig:Rb_deviation}}

\end{figure}

As an example, Fig.~\ref{fig:Rb_deviation} shows the deviation of $|\mathcal R_{b,\mathrm{abs}}|$ from unity for a cavity with $b=0.10$ m and $a=0.102$ m, in the frequency range $12$--$24$ GHz. The amplitude and phase deviations are of order \(10^{-4}\). This demonstrates that the ideal-conductor boundary field is a good approximation in this regime when an ideal central absorber is present in the cavity.

\begin{figure}[H]
    \centering
    \includegraphics[height=4.5cm]{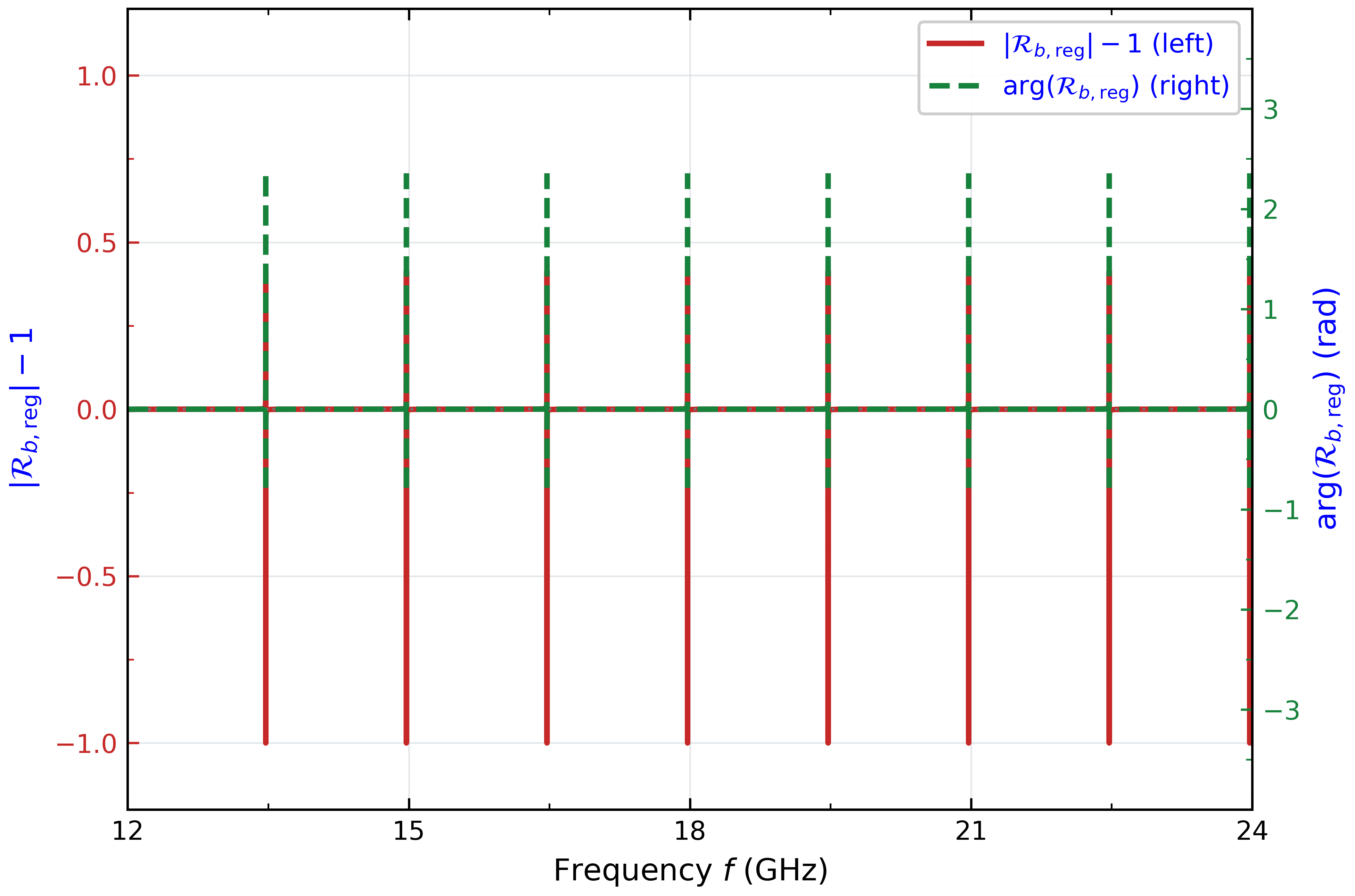}
    \quad
    \includegraphics[height=4.5cm]{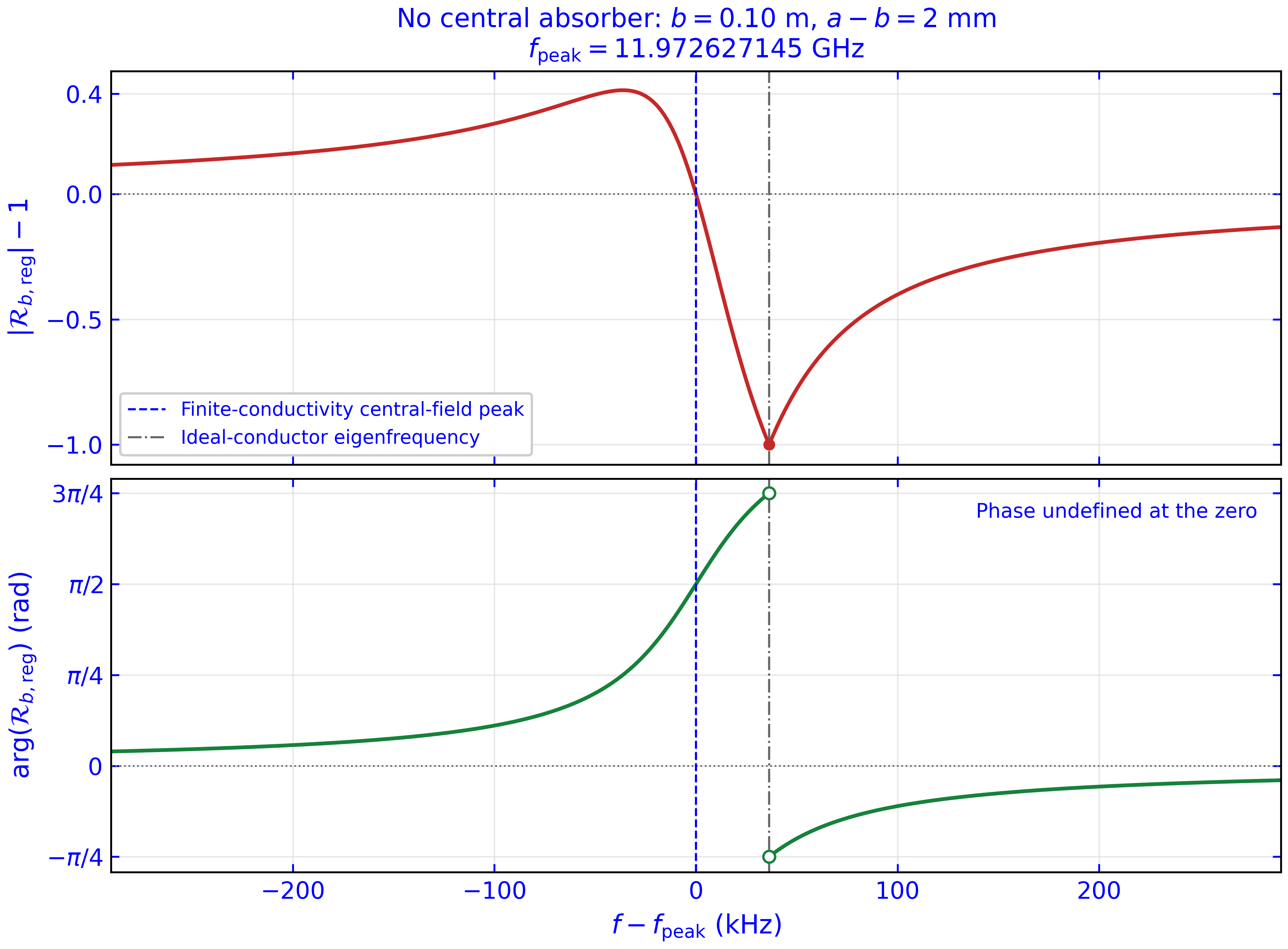}
    \caption{Inner-surface tangential electric-field response without a central absorber, calculated from the full finite-conductivity boundary matrix.
      The  red curves  display \(|\mathcal R_{b,\mathrm{reg}}|-1\), and the green curves show \(\arg\mathcal R_{b,\mathrm{reg}}\) in radians.
    The right graph shows the details near the resonant frequency \(f_{\mathrm{peak}}\simeq11.972627145\,\mathrm{GHz}\). The sphere parameters are \(b=0.10\,\mathrm m\), \(a-b=2\,\mathrm{mm}\), and \(\sigma=5.8\times10^7\,\mathrm{S/m}\).
  The blue dashed line in the right graph marks the resonant frequency where the field at the center peaks with a finite-conductivity shell; the gray dash-dotted line marks the eigenfrequency of the ideal-conductor spherical shell, \(f_{\mathrm{ideal}}\simeq11.972663416\,\mathrm{GHz}\), where \(D^{(j)}(k_0b)=0\). The boundary-field amplitude maximum lies at approximately \(36.27\,\mathrm{kHz}\) below \(f_{\mathrm{peak}}\), whereas the zero lies approximately \(36.27\,\mathrm{kHz}\) above it. The phase curve jumps $-\pi$ at  the eigenfrequency of the ideal-conductor spherical shell; open markers indicate the one-sided limits.    \label{fig:Rb_regular_resonance}}
\end{figure}

Without a central absorber, the regular cavity solution in Sec.~\ref{sect:hollow-cavity} yields a different boundary response. Using Eq.~\eqref{eq:finite_Ec_regular}, the tangential component of the field at the inner boundary of the shell can be expressed as
\begin{equation}
\tilde E_{c,\theta}(b,\theta)
=-\mathcal R_{b,\mathrm{reg}}E_{0}\sin\theta,\quad
\mathcal R_{b,\mathrm{reg}}
\equiv \frac{A_{c,\mathrm{reg}}D^{(j)}(k_0b)}{E_{0}}.
\label{eq:Rb_regular_definition}
\end{equation}
\(A_{c,\mathrm{reg}}\) can be obtained from the solution in Eq.~\ref{eq:A-reg-solu}. Similar to the previous case with an absorber, for a hollow cavity, $\mathcal R_{b,\mathrm{reg}}$ defined above compares the inner-surface field of the finite-conductivity shell with that of the ideal-conductor shell in Eq.~\eqref{eq:ideal_inner_boundary_field}. The definition of the coefficient $\mathcal R_{b,\mathrm{reg}}$ also applies on the polar axis, though both tangential fields vanish. The left graph in Fig.~\ref{fig:Rb_regular_resonance} shows the result over 12--24 GHz, where $\mathcal R_{b,\mathrm{reg}}\approx 1$ at most frequencies, except near the resonances. The right graph in Fig.~\ref{fig:Rb_regular_resonance} shows the details near the central-field peak frequency $f_{\rm peak}$ discussed in Eq.~\eqref{eq:Q_eighth_frequency_peak}, slightly below \(12\,\mathrm{GHz}\). One sees that for frequencies not far below $f_{\rm peak}$, $|\mathcal R_{b,\mathrm{reg}}| > 1$ and the phase lies in $(0,\pi/2)$. On the high-frequency side of $f_{\rm peak}$, $|\mathcal R_{b,\mathrm{reg}}|<1$, and at the eigenfrequency of the ideal-conductor shell, $|\mathcal R_{b,\mathrm{reg}}|=0$ with a $-\pi$ phase jump. This near-resonance pattern appears at each resonance peak in the left graph. Between adjacent peaks, $|\mathcal R_{b,\mathrm{reg}}|-1$ varies continuously from negative values on the high-frequency side of a lower peak to positive values on the low-frequency side of the adjacent higher peak; hence it must vanish somewhere in between. Similarly, there must also be a zero of the phase of $\mathcal R_{b,\mathrm{reg}}$ somewhere in between. We will see that within the thick-shell approximation these two zeros coincide, meaning that $\mathcal R_{b,\mathrm{reg}}=1$ at this point. These results can be understood theoretically by analyzing the behavior of the field solution as follows.

For \(a-b\gg\delta\), Eq.~\eqref{eq:Q_thick_finite_conductivity} can be used to yield
\begin{equation}
\begin{aligned}
\mathcal R_{b,\mathrm{reg}}
&\simeq\frac{D^{(j)}(k_0b)}{D^{(j)}(k_0b)-\zeta(f)j_1(k_0b)},\\
\zeta(f)&=\frac{\eta_s}{\eta_0}
\frac{D^{(h)}_1(k_sb)}{h_1^{(1)}(k_sb)}.
\end{aligned}
\label{eq:Rb_regular_thick}
\end{equation}
Note that the eigenfrequency \(f_{\mathrm{ideal}}\) of the ideal-conductor sphere is defined by \(D^{(j)}(k_0b)=0\). With finite conductivity, \(A_{c,\mathrm{reg}}\) remains finite, so at frequency \(f_{\mathrm{ideal}}\) Eq.~\eqref{eq:Rb_regular_definition} gives an exact zero of the inner-surface tangential field. However, the field at the center and the radial component of the field on the surface need not vanish at this frequency.
Also, at the frequency where $j_1(k_0b)=0$, we have $D^{(j)}(k_0b)\neq 0$ and then $\mathcal R_{b,\mathrm{reg}}\approx 1$, which is just the zero point of both $|\mathcal R_{b,\mathrm{reg}}|-1$ and the phase between two adjacent peak frequencies described in the previous paragraph. Away from the narrow resonances, the deviation of $\mathcal R_{b,\mathrm{reg}}$ from unity  is small since \(|\zeta j_1(k_0b)|\ll|D^{(j)}(k_0b)|\).

Near $f_{\rm peak}$, the spherical Bessel equation gives \(D^{(j)}(x)/j_1(x)\simeq-(1-2/x_0^2)(x-x_0)\), where  \(x_0=2\pi f_{\mathrm{ideal}}b/c\), with $c$ the speed of light. For a good conductor with \(\epsilon_s=\epsilon_0\), \(\mu_s=\mu_0\), and \(|k_sb|\gg1\), the convention \(e^{-i\omega t}\) gives \(\zeta\simeq(1+i)\sqrt{\omega\epsilon_0/(2\sigma)}\). The derivation of the following local approximation is given in Appendix~\ref{app:boundary_local_resonance}. Treating this slowly varying factor as constant in the vicinity of the resonance, we have
 \begin{equation}
\begin{aligned}
\mathcal R_{b,\mathrm{reg}}
&\simeq\frac{\Delta f-\gamma_f}{\Delta f+i\gamma_f},
\qquad \Delta f=f-f_{\mathrm{peak}},\\
\gamma_f&\simeq\frac{\Delta f_{\mathrm{FWHM}}^{(Q^2)}}{2}
\simeq36.27\,\mathrm{kHz},
\qquad f_{\mathrm{ideal}}\simeq f_{\mathrm{peak}}+\gamma_f.
\end{aligned}
\label{eq:Rb_regular_local}
\end{equation}
Here  \(\Delta f_{\mathrm{FWHM}}^{(Q^2)}\) is the width given in~\eqref{eq:Q_eighth_frequency_width}. Equation~\eqref{eq:Rb_regular_local} predicts \(\mathcal R_{b,\mathrm{reg}}\simeq1+i\) at \(\Delta f=-\gamma_f\), where the boundary-field amplitude is maximal, and \(\mathcal R_{b,\mathrm{reg}}\simeq i\) at the central-field peak, i.e. \(\Delta f=0\). Thus the maximum of the red curve in the upper panel of the right graph is approximately \(\sqrt{2}-1\), while its value at the central-field peak is approximately zero. At \(\Delta f\simeq+\gamma_f\), the tangential field vanishes and its phase is undefined; the one-sided phase limits are approximately \(3\pi/4\) and \(-\pi/4\), differing by \(\pi\). The phase jump therefore occurs at $f_{\rm ideal}$, where the boundary field is zero.
Thus, unlike the case with a central absorber, the standing-wave resonance allows a small conductor impedance to yield an appreciable correction to the inner-surface field, while the tangential-field continuity conditions remain satisfied.

\subsection{Conditions for the Validity of the Simplified Model}
\begin{figure}[H] \centering \includegraphics[width=0.75\textwidth] {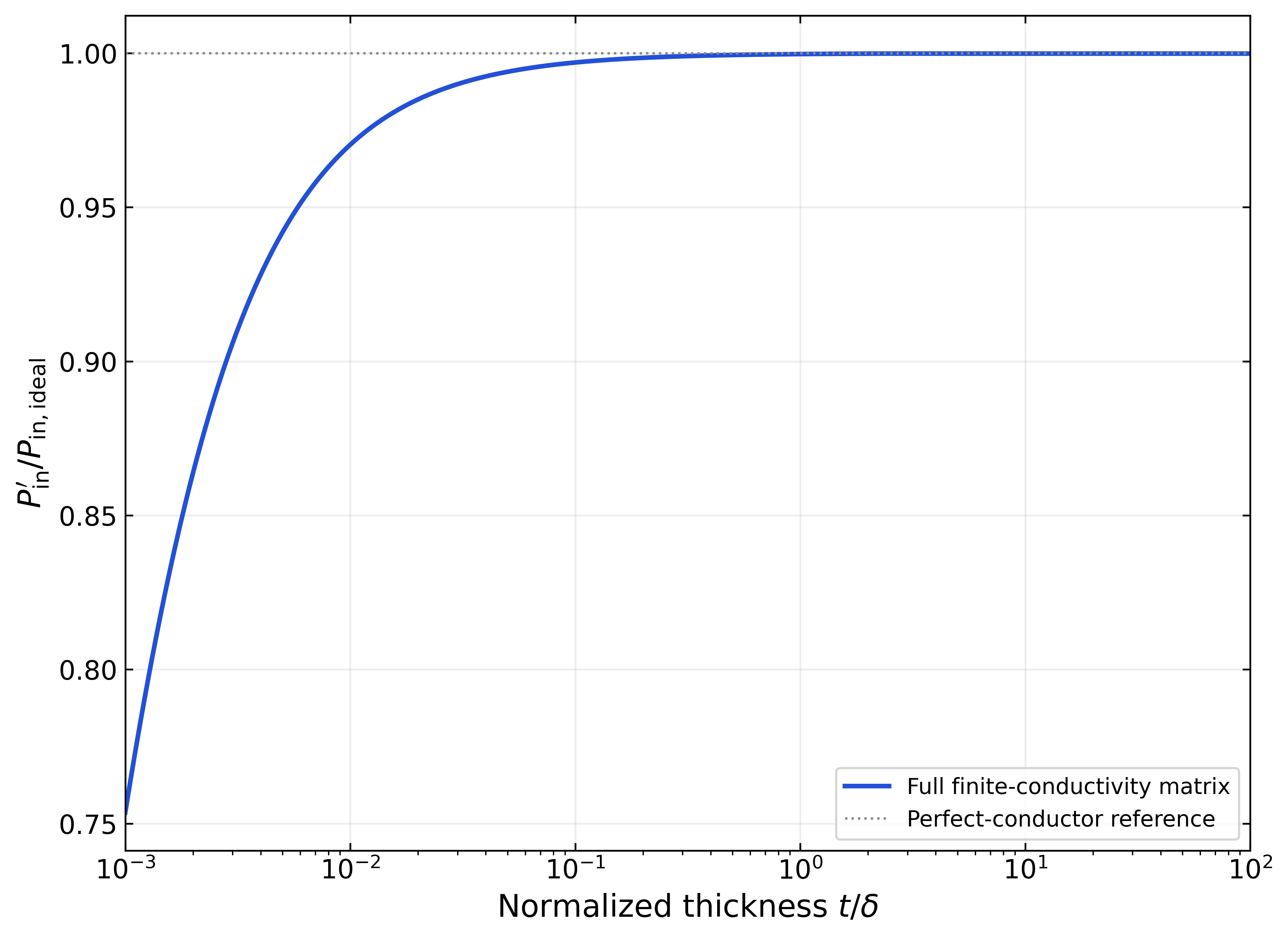}
\caption{Ratio of the absorbed power \(P'_{\mathrm{in}}\) for a finite-thickness, finite-conductivity spherical shell to the exact ideal-shell power \(P_{\mathrm{in}}\), as a function of the normalized thickness \(t/\delta\), with \(t=a-b\). The fixed parameters are \(b=0.10\,\mathrm m\), \(f=12\,\mathrm{GHz}\), and \(\sigma=5.8\times10^7\,\mathrm{S/m}\).
The gray dotted line marks \(P'_{\mathrm{in}}/P_{\mathrm{in}}=1\). \label{fig:Pin_ratio_thickness}}
\end{figure}

The main distinction between the simplified ideal thin-shell model of Sec.~\ref{sec:ideal_shell} and the finite-conductivity model is the inclusion of the homogeneous electromagnetic solution in the conducting shell. For the central-absorber configuration, the ideal-shell power is a good approximation when the conductor impedance is small and the shell thickness \(a-b\) greatly exceeds the skin depth.
Fig.~\ref{fig:Pin_ratio_thickness} shows the ratio of the ingoing power $P_{\mathrm{in}}'$ of Eq.~\eqref{eq:Pin_prime_exact} for the finite-conductivity shell to $P_{\mathrm{in}}$ of Eq.~\eqref{eq:P-ideal} for the ideal thin shell with $R=b$, as the thickness $t=a-b$ varies.
With the parameters of Fig.~\ref{fig:Pin_ratio_thickness}, the absorbed power is only about \(0.0306\%\) below the exact ideal-shell value when the thickness $t$ equals the skin depth \(\delta\). The suppression becomes appreciable as the thickness is reduced well below the skin depth, \(t\ll\delta\), where the ideal-shell model increasingly overestimates the absorbed power.

Fig.~\ref{fig:Pin_ratio_thickness} clearly shows that, for a realistic shell with finite conductivity, the shell thickness cannot be reduced arbitrarily.
As the shell thickness \(t\) decreases, the ability of the conductor to shield electromagnetic fields and support surface currents is weakened.
Field penetration and Ohmic loss caused by finite conductivity then become non-negligible.
Therefore, the ideal thin-shell model should not be interpreted simply as first taking
\(a-b\to 0\) under finite-conductivity conditions.

More precisely, the ideal model corresponds to an ordered limit: one first takes the conductivity
\(\sigma\to\infty\), so that the shell approaches an ideal conductor, and then lets the shell thickness
\(t\to 0\), obtaining the result for an ideal conducting thin layer.
If \(t\to 0\) is taken first at finite \(\sigma\), the effective sheet conductance
\(\sigma\times t\) also tends to zero, and the thin layer gradually loses its ability to support surface currents and shield electromagnetic fields.
At fixed \(b\), \(\omega\), and nonzero \(E_{0}\), these two ordered limits can be evaluated as
\begin{equation}
    \lim_{t\to 0^+}\lim_{\sigma\to\infty}
    \frac{P'_{\mathrm{in}}(t,\sigma)}{P_{\mathrm{in}}}=1,
    \qquad
    \lim_{\sigma\to\infty}\lim_{t\to 0^+}
    \frac{P'_{\mathrm{in}}(t,\sigma)}{P_{\mathrm{in}}}=0.
\end{equation}
This also shows that the ideal thin-layer result implicitly assumes an ideal conductor, not merely a vanishing geometrical thickness.
For realistic good conductors such as copper, the skin depth $\delta$ is of order $\mu$m. The shell thickness can always be chosen much larger than the skin depth, in which case the ideal thin-shell model provides a good estimate of the ingoing power for the ideal-absorber case.

\section{Conclusion}
\label{sec:conclusion}

In this work, we studied the ordinary electromagnetic response of a
conducting spherical shell to dark photon dark matter using a spherical
mode expansion and boundary matching. In the long-wavelength regime
\(|\mathbf k'|a\ll1\), the dark-photon drive is approximately uniform
over the shell. Choosing the polarization direction of the dark photon as the \(z\) axis,
only the axisymmetric electric-dipole mode \(l=1,m=0\) is excited.
The field solutions describe both the cavity near field and the
exterior radiation, while retaining spherical geometry in the boundary
conditions.

We first studied the spherical cavity with an ideal thin shell. The resonant
frequencies are obtained by solving Eq.~\eqref{eq:EigenEq-Ideal}. The surface
current density varies as $\sin\theta$ with the polar angle $\theta$, and its
amplitude as a function of the sphere radius $R$ reaches a maximum at
$R=\sqrt{2}/k_0$, with a $4/3$-fold enhancement over the planar case.
With an absorbing boundary condition at the center,
in the large-$R$ or high-frequency limit the total power flowing toward the center is
proportional to the shell area and independent of frequency.
Similar to the surface current density, the absorbed power per unit surface area as a function of $R$
also has a maximum at the value of $R$ where the current is maximal.

The ideal conducting thin-shell solution was then extended to a shell with
finite thickness and finite conductivity by retaining both the
dark-photon-induced particular solution and the homogeneous
electromagnetic waves in the conducting layer.
For a hollow cavity, finite conductivity introduces
loss and makes the resonant frequencies of the cavity complex with a nonzero imaginary part,
giving finite amplitudes and linewidths for the electromagnetic field as a function of either the
cavity radius or the frequency. It is worth noting that the resonant electric-field
amplitude increases slightly for higher-order resonances, unlike in the
cylindrical haloscope analysis discussed in the literature.  We consider a spherical cavity with an inner radius of $0.10$\,m as an example. The central electric field at the resonant frequency near 12\,GHz is $7.28\times 10^{-4}$\,V/m, which is sizable and lies within the reach of a Rydberg-atom-based microwave detector.
The resonance is narrow, with a full width at half maximum of \(Q^2\), or equivalently of the squared central-field amplitude at fixed driving amplitude, of approximately \(72.54\,\mathrm{kHz}\), as given in Eq.~\eqref{eq:Q_eighth_frequency_width}.
  If we take \(10^{-6}\,\mathrm{V/m}\) as the sensitivity for a Rydberg-atom-based detector with one second integration time~\cite{Tu2023}, the frequency offsets would be \(f-f_{\mathrm{peak}}\approx\pm26.4\,\mathrm{MHz}\) for the central-field amplitude to decrease to this threshold. At fixed \(f=12\,\mathrm{GHz}\), this field-amplitude threshold is reached at inner-radius offsets \(b-b_{\mathrm{peak}}\approx\pm0.22\,\mathrm{mm}\).
Although the resonance bandwidth is much larger than the dark-matter bandwidth at this example frequency and inner radius, which justifies the narrow-dark-matter-bandwidth assumption, this may no longer hold for larger cavities and larger dark-matter masses, in which case the dark-matter spectral profile must be taken into account. We leave this for future work.
Moreover, placing a detector at the center of the sphere may modify the electric field in the cavity, which requires a more precise, case-by-case analysis or simulation.

With an ideal central absorber modeling an ideally absorbing detector, the regular solution is replaced by
the ingoing spherical wave \(h_1^{(2)}(k_0r)\), and the ingoing power
is obtained from the Poynting flux, as in
Eq.~\eqref{eq:Pin_prime_exact}.
The results recover the
surface-area scaling in Eq.~\eqref{eq:Pin_high_frequency} when
\(k_0b\gg1\) and the conductor response is almost indistinguishable from that of the
ideal conductor boundary condition. At fixed driving-field amplitude, this
limit explains the weak frequency dependence of the received power
in the range studied. For the copper-shell example with
\(b=0.10\,\mathrm{m}\), \( a-b=0.002\,\mathrm{m}\), and
\(f=12\)--\(24\,\mathrm{GHz}\), the deviation  of
\(\mathcal R_{b,\mathrm{abs}}\), defined in Eq.~\eqref{eq:Rb_definition}, from unity
is of order \(10^{-4}\). Together with the large value of \(k_0b\),
this supports the use of the ideal high-frequency power estimate
for these parameters.

The situation considered in this work is still idealized in several respects: the conductor is assumed to be homogeneous and isotropic, with a constant local Ohmic conductivity and a response governed by the classical skin effect. Strong material dispersion, superconductivity, magnetic response beyond that captured by the assumed constitutive parameters, and the anomalous skin effect lie outside the scope of this description.
The restriction to a single $l=1,m=0$
mode also assumes a uniform drive and spherical boundaries. Openings, supports, feed lines, nonspherical surfaces, and realistic receiver structures can couple additional multipoles; such configurations require a more complete multipole treatment or numerical full-wave simulations.
Moreover, in a real experiment with a detector placed inside the cavity, both reflection and absorption are present, so the actual situation lies somewhere between the two idealized cases discussed here. In Ref.~\cite{Gue2024Dish}, the power received by a horn antenna at the focus of a spherical reflector is studied, and the results indicate that the received power may be substantially lower than a simple geometric-focusing estimate. The present solutions can serve as an analytic benchmark and a starting point for assessing more realistic spherical detector designs.

\appendix

\section{Relations for Spherical Bessel/Hankel Functions and Their Derivatives}
\label{app:spherical_functions}

The spherical Bessel and Hankel functions used in the field expansions
are summarized below. Throughout this appendix, \(x\) denotes a
dimensionless argument, and a prime denotes differentiation with
respect to that argument.

\subsection*{A.1 Spherical Bessel Functions and Derivatives}

The spherical Bessel functions are defined by
\[
j_l(x)=\sqrt{\frac{\pi}{2x}}J_{l+1/2}(x),
\qquad
y_l(x)=\sqrt{\frac{\pi}{2x}}Y_{l+1/2}(x).
\]
Their derivatives satisfy
\begin{align}
j_l'(x)
&=\frac{l}{x}j_l(x)-j_{l+1}(x),
\label{eq:app_j_derivative_forward}
\\
y_l'(x)
&=\frac{l}{x}y_l(x)-y_{l+1}(x).
\label{eq:app_y_derivative_forward}
\end{align}
For \(l\geq1\), equivalent forms are
\begin{align}
j_l'(x)
&=j_{l-1}(x)-\frac{l+1}{x}j_l(x),
\label{eq:app_j_derivative_backward}
\\
y_l'(x)
&=y_{l-1}(x)-\frac{l+1}{x}y_l(x).
\label{eq:app_y_derivative_backward}
\end{align}
In particular, for \(l=1\),
\begin{equation}
j_1(x)=\frac{\sin x}{x^2}-\frac{\cos x}{x},
\qquad
y_1(x)=-\frac{\cos x}{x^2}-\frac{\sin x}{x}.
\label{eq:app_j1_y1}
\end{equation}

\subsection*{A.2 Spherical Hankel Functions and Derivatives}

The spherical Hankel functions are defined by
\[
h_l^{(1)}(x)=j_l(x)+iy_l(x),
\qquad
h_l^{(2)}(x)=j_l(x)-iy_l(x).
\]
For \(l\geq1\), their derivatives satisfy
\begin{align}
\frac{d h_l^{(1)}(x)}{dx}
&=\frac{l}{x}h_l^{(1)}(x)-h_{l+1}^{(1)}(x)
=h_{l-1}^{(1)}(x)-\frac{l+1}{x}h_l^{(1)}(x),
\label{eq:app_h1_derivative}
\\
\frac{d h_l^{(2)}(x)}{dx}
&=\frac{l}{x}h_l^{(2)}(x)-h_{l+1}^{(2)}(x)
=h_{l-1}^{(2)}(x)-\frac{l+1}{x}h_l^{(2)}(x).
\label{eq:app_h2_derivative}
\end{align}
With the time dependence \(e^{-i\omega t}\) adopted in this paper,
\(h_l^{(1)}(k_0r)\) represents an outgoing spherical wave and
\(h_l^{(2)}(k_0r)\) represents an ingoing spherical wave for real
\(k_0>0\).

\subsection*{\texorpdfstring{A.3 Special Case \(l=1\)}{A.3 Special Case l=1}}

For the electric-dipole mode considered here, the derivative
combinations entering the tangential electric field are
\begin{align}
D_1^{(h)}(x)
&=\frac{1}{x}\frac{d}{dx}
\left[xh_1^{(1)}(x)\right]
=h_0^{(1)}(x)-\frac{h_1^{(1)}(x)}{x},
\label{eq:app_Dh_outgoing}
\\
D_2^{(h)}(x)
&=\frac{1}{x}\frac{d}{dx}
\left[xh_1^{(2)}(x)\right]
=h_0^{(2)}(x)-\frac{h_1^{(2)}(x)}{x}.
\label{eq:app_Dh_incoming}
\end{align}
The corresponding combination for the regular cavity solution is
\[
D^{(j)}(x)
=\frac{1}{x}\frac{d}{dx}\left[xj_1(x)\right]
=j_0(x)-\frac{j_1(x)}{x}.
\]
When the derivative is taken with respect to the physical radius,
the chain rule gives
\[
D_2^{(h)}(k_0r)
=\frac{1}{k_0r}\frac{d}{dr}
\left[rh_1^{(2)}(k_0r)\right],
\]
with analogous relations for \(D_1^{(h)}\) and \(D^{(j)}\).
These identities are used in the boundary-matching equations to
express the tangential fields through the corresponding mode
coefficients.

\subsection*{A.4 Numerically Stable Form}

For \(l=1\), the spherical Hankel functions have the exact expressions
\[
h_1^{(1)}(x)
=-e^{ix}\frac{x+i}{x^2},
\qquad
h_1^{(2)}(x)
=-e^{-ix}\frac{x-i}{x^2}.
\]
Consequently, the following ratio formulas are exact wherever the
ratios are defined:
\begin{align}
\frac{h_1^{(1)}(x_2)}{h_1^{(1)}(x_1)}
&=
e^{i(x_2-x_1)}
\left(\frac{x_1}{x_2}\right)^2
\frac{x_2+i}{x_1+i},
\label{eq:app_h1_exact_ratio}
\\
\frac{h_1^{(2)}(x_1)}{h_1^{(2)}(x_2)}
&=
e^{-i(x_1-x_2)}
\left(\frac{x_2}{x_1}\right)^2
\frac{x_1-i}{x_2-i}.
\label{eq:app_h2_exact_ratio}
\end{align}
These identities do not require a large-argument approximation.

For a passive conducting layer with the \(e^{-i\omega t}\)
convention, the wave-number branch is chosen such that
\(\operatorname{Im}k_s>0\). Taking \(x_1=k_sb\) and \(x_2=k_sa\),
where \(a>b\), both exponential factors in
Eqs.~\eqref{eq:app_h1_exact_ratio}
and~\eqref{eq:app_h2_exact_ratio} have modulus
\[
\left|e^{ik_s(a-b)}\right|
=e^{-\operatorname{Im}(k_s)(a-b)}.
\]
Using basis functions normalized at the appropriate interfaces
therefore avoids separately evaluating exponentially large Hankel
functions inside the metal. This rescaling preserves the
boundary-matching equations. Extremely small propagation factors
may still underflow in finite-precision arithmetic; neglecting such
factors corresponds to neglecting the exponentially weak coupling
between the two interfaces, while finite-conductivity corrections
remain in the local wave-number and impedance factors.

\section{\texorpdfstring{Absorbed Power \(P'_{\rm in}\) for the Ideal Central Absorber} {Central Absorbed Power}}
\label{app:central_absorbed_power}

This appendix derives the power carried by the ingoing cavity mode
using the same coefficient \(A_{c,\mathrm{abs}}\) as in
Sec.~\ref{sec:finite_absorbing}. The complex field amplitudes use the
peak-amplitude convention with time dependence \(e^{-i\omega t}\).
The vacuum wave number \(k_0\) and impedance \(\eta_0\) are real and
positive, and the following expressions apply for \(\omega>0\).

For the axisymmetric electric-dipole mode, the tangential
components are written as
\[
E_\theta(r,\theta)=e_\theta(r)\sin\theta,
\qquad
H_\varphi(r,\theta)=h_\varphi(r)\sin\theta.
\]
The time-averaged power through a sphere of radius \(r_0\), with
the positive direction taken to be radially outward, is
\begin{align}
P(r_0)
&=\int_{r=r_0}
\langle\mathbf S\rangle\cdot\hat{\mathbf r}\,dA
\notag\\
&=\frac{r_0^2}{2}
\int_0^{2\pi}\int_0^\pi
\operatorname{Re}\!\left[
E_\theta(r_0,\theta)H_\varphi^*(r_0,\theta)
\right]
\sin\theta\,d\theta\,d\varphi
\notag\\
&=\frac{4\pi r_0^2}{3}
\operatorname{Re}\!\left[
e_\theta(r_0)h_\varphi^*(r_0)
\right],
\label{eq:app_radial_average_power}
\end{align}
where the factor $4\pi/3$ follows from
\[
\int_0^{2\pi}\int_0^\pi
\sin^3\theta\,d\theta\,d\varphi
=\frac{8\pi}{3},
\]
together with an additional factor of \(1/2\) from time averaging.
For the ingoing-wave solution, the tangential fields are
\[
E_\theta(r,\theta)
=-A_{c,\mathrm{abs}}D_2^{(h)}(k_0r)\sin\theta
=-\frac{A_{c,\mathrm{abs}}}{k_0r}
\frac{d}{dr}\left[rh_1^{(2)}(k_0r)\right]\sin\theta,
\]
\[
H_\varphi(r,\theta)
=-\frac{iA_{c,\mathrm{abs}}}{\eta_0}
h_1^{(2)}(k_0r)\sin\theta.
\]
These expressions retain the normalization used in the main text.
If the same ingoing field is instead written as \(H_\varphi=C h_1^{(2)}(k_0r)\sin\theta\), using the magnetic-field normalization employed in Sec.~\ref{sec:ideal_shell}, the two amplitude conventions are related by
\[
C=-\frac{iA_{c,\mathrm{abs}}}{\eta_0}.
\]
This relation converts the normalization of the same field; it does not mean that the finite-conductivity amplitude and the ideal-shell coefficient \(C_c\) are equal. The impedance and phase factors must be retained when changing amplitude conventions.

To distinguish the complex flux from the time-averaged power,
define
\[
\mathcal P(r_0)
\equiv
\frac{1}{2}
\int_{r=r_0}
(\mathbf E\times\mathbf H^*)\cdot\hat{\mathbf r}\,dA,
\qquad
P(r_0)=\operatorname{Re}\mathcal P(r_0).
\]
For real \(x>0\), the ingoing Hankel function and its derivative
combination satisfy
\[
h_1^{(2)}(x)
=-e^{-ix}\frac{x-i}{x^2},
\qquad
D_2^{(h)}(x)
=e^{-ix}
\left(\frac{i}{x}+\frac{1}{x^2}-\frac{i}{x^3}\right),
\]
and hence
\[
-iD_2^{(h)}(x)\left[h_1^{(2)}(x)\right]^*
=-\frac{1}{x^2}+\frac{i}{x^5}.
\]
Substitution into the complex flux gives
\begin{align}
\mathcal P(r_0)
&=
-\frac{4\pi i|A_{c,\mathrm{abs}}|^2r_0^2}{3\eta_0}
D_2^{(h)}(k_0r_0)
\left[h_1^{(2)}(k_0r_0)\right]^*
\notag\\
&=
\frac{4\pi|A_{c,\mathrm{abs}}|^2}{3\eta_0k_0^2}
\left[
-1+\frac{i}{(k_0r_0)^3}
\right].
\label{eq:app_incoming_complex_power}
\end{align}
The negative real part represents inward energy transport relative
to the outward surface normal. The positive inward power is therefore
\begin{equation}
P'_{\rm in}
=-P(r_0)
=-\operatorname{Re}\mathcal P(r_0)
=\frac{4\pi|A_{c,\mathrm{abs}}|^2}{3\eta_0k_0^2},
\label{eq:app_incoming_absorbed_power}
\end{equation}
in agreement with Eq.~\eqref{eq:Pin_prime_exact}.
The imaginary part of
Eq.~\eqref{eq:app_incoming_complex_power}
is the reactive contribution associated with the near field and
does not contribute to the time-averaged absorbed power.

The ingoing-wave solution applies in the vacuum region
\(R_d<r<b\), where \(R_d\) is the finite radius of the ideal
central absorber and \(b\) is the inner radius of the conducting
shell. Since this vacuum region contains no distributed sources
or losses for the ordinary electromagnetic field in the adopted
model, the net time-averaged power is independent of the integration
radius \(r_0\). It may therefore be evaluated just outside the
absorber at \(r_0=R_d^+\), or on the cavity side of the shell at
\(r_0=b^-\).
Under the assumed ideal matching condition, the
inward power in Eq.~\eqref{eq:app_incoming_absorbed_power}
is fully absorbed by the central absorbing region.

\section{Resonance poles for a spherical shell with $b=0.10$~m, $a=0.102$~m, and $\sigma=5.8\times10^7$~S/m}
\label{app:resonance}
\begin{center}
\footnotesize
\begin{table}
\begin{tabular}{crrr}
  \hline
$n$ & $f=\mathrm{Re}\,\omega/2\pi$ (GHz) & $\gamma=-\mathrm{Im}\,\omega$ ($s^{-1}$) & $|\mathbf E_c(0)|$ (V/m)  \\
\hline
1  & 1.309101  & 1.022956e5 & 2.266e-4 \\
2  & 2.918500  & 1.184932e5 & 3.550e-4 \\
3  & 4.445256  & 1.416861e5 & 4.414e-4 \\
4  & 5.957446  & 1.623277e5 & 5.123e-4 \\
5  & 7.464200  & 1.808467e5 & 5.741e-4 \\
6  & 8.968310  & 1.977316e5 & 6.296e-4 \\
7  & 10.470930 & 2.133316e5 & 6.806e-4   \\
8  & 11.972627 & 2.278934e5 & 7.279e-4   \\
9  & 13.473712 & 2.415959e5 & 7.724e-4   \\
10 & 14.974369 & 2.545731e5 & 8.143e-4   \\
11 & 16.474716 & 2.669277e5 & 8.542e-4   \\
12 & 17.974832 & 2.787407e5 & 8.923e-4   \\
13 & 19.474769 & 2.900770e5 & 9.289e-4   \\
14 & 20.974566 & 3.009898e5 & 9.640e-4   \\
15 & 22.474252 & 3.115228e5 & 9.979e-4   \\
16 & 23.973847 & 3.217130e5 & 1.031e-3   \\
\end{tabular}
\caption{Resonance poles of the 16 lowest $l=1, m=0$ electric cavity modes for a spherical shell with $b=0.10$~m, $a=0.102$~m, and $\sigma=5.8\times10^7$~S/m.\label{tab:resnances}}
\end{table}
\end{center}

\newpage
\section{Local Resonance Approximation for the Boundary Field without a Central Absorber}
\label{app:boundary_local_resonance}

This appendix derives the local response in Eq.~\eqref{eq:Rb_regular_local}
for the regular \(l=1,\,m=0\) cavity mode without a central absorber.
The inner radius \(b\) is fixed, and the time convention is
\(e^{-i\omega t}\), with \(\omega=2\pi f\).
We assume a thick shell, \(a-b\gg\delta\), and a good conductor,
\(\sigma\gg\omega\epsilon_0\), with
\(\epsilon_s=\epsilon_0\), \(\mu_s=\mu_0\), and \(|k_sb|\gg1\).
The derivation concerns a single narrow resonance, within which the
conductor correction and the smooth prefactors can be treated as constant.
We use the previously defined driving amplitude \(E_0\equiv E_{0z}\).

\subsection*{D.1 Local expansion about the ideal-conductor eigenfrequency}

For brevity, define
\begin{equation}
\begin{gathered}
D(x)\equiv D^{(j)}(x)=\frac{1}{x}\frac{d}{dx}[xj_1(x)],
\qquad x=\frac{2\pi fb}{c},\\
f_0\equiv f_{\mathrm{ideal}},\qquad x_0=\frac{2\pi f_0b}{c},
\qquad D(x_0)=0,\quad j_1(x_0)\ne0.
\end{gathered}
\label{eq:app_local_definitions}
\end{equation}
Here \(c\) is the vacuum speed of light. The expansion point is the
ideal-conductor eigenfrequency, rather than the shifted central-field peak.
The thick-shell solution in Eqs.~\eqref{eq:Q_thick_finite_conductivity}
and~\eqref{eq:Rb_regular_thick} gives
\begin{equation}
\frac{A_{c,\mathrm{reg}}}{E_0}
\simeq\frac{1}{D(x)-\zeta j_1(x)},
\qquad
\mathcal R_{b,\mathrm{reg}}
\simeq\frac{D(x)}{D(x)-\zeta j_1(x)}.
\label{eq:app_local_starting_response}
\end{equation}

Let \(u(x)=xj_1(x)\). The spherical Bessel equation implies
\begin{equation}
u''+\left(1-\frac{2}{x^2}\right)u=0,
\qquad \frac{D(x)}{j_1(x)}=\frac{u'(x)}{u(x)}.
\label{eq:app_local_bessel_equation}
\end{equation}
Since \(u'(x_0)=0\) and \(u(x_0)\ne0\),
\begin{equation}
\left.\frac{d}{dx}\left(\frac{D(x)}{j_1(x)}\right)\right|_{x_0}
=\left.\left[\frac{u''}{u}-\left(\frac{u'}{u}\right)^2\right]\right|_{x_0}
=-\left(1-\frac{2}{x_0^2}\right).
\label{eq:app_local_bessel_slope}
\end{equation}
The first-order expansion can therefore be written as
\begin{equation}
\begin{aligned}
\frac{D(x)}{j_1(x)}
&\simeq-\left(1-\frac{2}{x_0^2}\right)(x-x_0)
=-\kappa(f-f_0),\\
\kappa&\equiv\left(1-\frac{2}{x_0^2}\right)\frac{2\pi b}{c}.
\end{aligned}
\label{eq:app_local_linearization}
\end{equation}
The parameter \(\kappa\) has units of time and is positive for the
eigenfrequencies considered here.

\subsection*{D.2 Good-conductor approximation for the boundary correction}

The correction appearing in Eq.~\eqref{eq:app_local_starting_response} is
\begin{equation}
\zeta(f)=\frac{\eta_s}{\eta_0}
\frac{D_1^{(h)}(k_sb)}{h_1^{(1)}(k_sb)},
\qquad D_1^{(h)}(z)=\frac{1}{z}\frac{d}{dz}[zh_1^{(1)}(z)].
\label{eq:app_local_zeta_definition}
\end{equation}
With the adopted time convention, the good-conductor limit gives
\begin{equation}
k_s\simeq(1+i)\sqrt{\frac{\omega\mu_0\sigma}{2}},
\qquad
\frac{\eta_s}{\eta_0}
\simeq(1-i)\sqrt{\frac{\omega\epsilon_0}{2\sigma}},
\label{eq:app_local_conductor_parameters}
\end{equation}
where \(\eta_s=\omega\mu_0/k_s\) and
\(\eta_0=\sqrt{\mu_0/\epsilon_0}\).
For \(|z|\gg1\), the asymptotic form
\(h_1^{(1)}(z)\simeq-e^{iz}/z\) yields
\begin{equation}
\frac{D_1^{(h)}(z)}{h_1^{(1)}(z)}
=\frac{[zh_1^{(1)}(z)]'}{zh_1^{(1)}(z)}\simeq i.
\label{eq:app_local_hankel_asymptotic}
\end{equation}
Combining these expressions and evaluating the slowly varying correction
at \(f_0\), we obtain
\begin{equation}
\begin{gathered}
\zeta(f)\simeq\zeta(f_0)
\simeq i(1-i)\sqrt{\frac{\omega_0\epsilon_0}{2\sigma}}
=(1+i)s_0,\\
s_0\equiv\sqrt{\frac{\omega_0\epsilon_0}{2\sigma}},
\qquad \omega_0=2\pi f_0.
\end{gathered}
\label{eq:app_local_zeta_limit}
\end{equation}

\subsection*{D.3 Peak shift, linewidth, and the local boundary response}

Define the frequency scale
\begin{equation}
\gamma_f\equiv\frac{s_0}{\kappa}
=\frac{c}{2\pi b(1-2/x_0^2)}
\sqrt{\frac{\omega_0\epsilon_0}{2\sigma}}.
\label{eq:app_local_gamma}
\end{equation}
In the same narrow interval, take \(j_1(x)\simeq j_1(x_0)\).
Equations~\eqref{eq:app_local_starting_response},
\eqref{eq:app_local_linearization}, and~\eqref{eq:app_local_zeta_limit}
then give
\begin{equation}
\begin{aligned}
\frac{A_{c,\mathrm{reg}}}{E_0}
&\simeq\frac{1}{j_1(x_0)[-\kappa(f-f_0)-(1+i)s_0]}\\
&=-\frac{1}{\kappa j_1(x_0)}
\frac{1}{f-f_0+\gamma_f+i\gamma_f}.
\end{aligned}
\label{eq:app_local_central_coefficient}
\end{equation}
The central-field amplification factor
\(Q=(2/3)|A_{c,\mathrm{reg}}/E_0|\) therefore obeys
\begin{equation}
Q^2(f)\simeq\frac{4}{9\kappa^2|j_1(x_0)|^2}
\frac{1}{(f-f_0+\gamma_f)^2+\gamma_f^2}.
\label{eq:app_local_lorentzian}
\end{equation}
The maximum occurs where the real squared term in the denominator vanishes:
\begin{equation}
f_{\mathrm{peak}}\simeq f_0-\gamma_f,
\qquad f_{\mathrm{ideal}}\simeq f_{\mathrm{peak}}+\gamma_f.
\label{eq:app_local_peak_shift}
\end{equation}
Writing \(\Delta f=f-f_{\mathrm{peak}}\), the normalized line shape and its
full width at half maximum are
\begin{equation}
\frac{Q^2(f)}{Q_{\mathrm{peak}}^2}
\simeq\frac{\gamma_f^2}{\Delta f^2+\gamma_f^2},
\qquad
\Delta f_{\mathrm{FWHM}}^{(Q^2)}\simeq2\gamma_f.
\label{eq:app_local_linewidth}
\end{equation}
Thus \(\gamma_f\) is the half-width of \(Q^2\), or equivalently of the
squared central-field amplitude at fixed driving amplitude.
Here \(Q\) denotes field amplification, not the cavity quality factor.
For the resonance near \(12\,\mathrm{GHz}\) with \(b=0.10\,\mathrm m\),
\(a-b=2\,\mathrm{mm}\), and \(\sigma=5.8\times10^7\,\mathrm{S/m}\),
the width \(72.54\,\mathrm{kHz}\) in
Eq.~\eqref{eq:Q_eighth_frequency_width} gives
\(\gamma_f\simeq36.27\,\mathrm{kHz}\).
Within this single-pole approximation, the angular-frequency decay rate
\(\gamma=-\operatorname{Im}\omega\) used in
Appendix~\ref{app:resonance} satisfies \(\gamma\simeq2\pi\gamma_f\).

Substituting the same expansions into the boundary-field ratio yields
\begin{equation}
\begin{aligned}
\mathcal R_{b,\mathrm{reg}}
&\simeq\frac{-\kappa(f-f_0)}{-\kappa(f-f_0)-(1+i)s_0}\\
&=\frac{f-f_0}{f-f_0+(1+i)\gamma_f}
\simeq\frac{\Delta f-\gamma_f}{\Delta f+i\gamma_f}.
\end{aligned}
\label{eq:app_local_boundary_response}
\end{equation}
In the final step, \(f-f_0\simeq\Delta f-\gamma_f\) has been used.
This recovers Eq.~\eqref{eq:Rb_regular_local}: the denominator controls
the central-field resonance, whereas the numerator vanishes at the
ideal-conductor eigenfrequency.

\subsection*{D.4 Amplitude extrema, phase change, and range of validity}

Let \(\mathcal R=\mathcal R_{b,\mathrm{reg}}\). From
Eq.~\eqref{eq:app_local_boundary_response},
\begin{equation}
|\mathcal R|^2\simeq
\frac{(\Delta f-\gamma_f)^2}{\Delta f^2+\gamma_f^2},
\qquad
\frac{d|\mathcal R|^2}{d(\Delta f)}\simeq
\frac{2\gamma_f(\Delta f^2-\gamma_f^2)}
{(\Delta f^2+\gamma_f^2)^2}.
\label{eq:app_local_amplitude_derivative}
\end{equation}
The stationary points lie at \(\Delta f=\pm\gamma_f\).
Together with the central-field peak, the three characteristic values are
\begin{equation}
\mathcal R(-\gamma_f)\simeq1+i,
\qquad\mathcal R(0)\simeq i,
\qquad\mathcal R(+\gamma_f)\simeq0.
\label{eq:app_local_characteristic_values}
\end{equation}
The normalized boundary-field amplitude \(|\mathcal R|\) has a local maximum
of approximately \(\sqrt{2}\) at
\(\Delta f=-\gamma_f\), corresponding to
\(|\mathcal R|-1\simeq\sqrt{2}-1\) in Fig.~\ref{fig:Rb_regular_resonance}.
At the central-field peak, \(|\mathcal R|-1\simeq0\), but the boundary
field does not vanish: its normalized complex amplitude is approximately
\(i\). The boundary-field zero instead occurs at
\(\Delta f=+\gamma_f\), where \(|\mathcal R|-1=-1\) within the local model.

Near this zero, set \(\varepsilon=\Delta f-\gamma_f\).
For \(|\varepsilon|\ll\gamma_f\),
\begin{equation}
\mathcal R\simeq
\frac{\varepsilon}{\gamma_f(1+i)+\varepsilon}
\simeq\frac{\varepsilon}{2\gamma_f}(1-i).
\label{eq:app_local_phase_zero}
\end{equation}
The one-sided phase limits are therefore \(3\pi/4\) for
\(\varepsilon<0\) and \(-\pi/4\) for \(\varepsilon>0\).
They differ by \(\pi\), while the phase at the zero itself is undefined.
The phase reversal is associated with the boundary-field zero at
\(f_{\mathrm{ideal}}\simeq f_{\mathrm{peak}}+\gamma_f\), rather than with
the maximum of the central field.

The equality between the peak shift and the half-width follows specifically
from \(\operatorname{Re}\zeta\simeq\operatorname{Im}\zeta\) in the
good-conductor approximation used above. More generally, freezing
\(\zeta\) at \(f_0\) in the same local expansion gives, for the passive
resonance considered here,
\begin{equation}
f_{\mathrm{ideal}}-f_{\mathrm{peak}}
\simeq\frac{\operatorname{Re}\zeta(f_0)}{\kappa},
\qquad
\frac{\Delta f_{\mathrm{FWHM}}^{(Q^2)}}{2}
\simeq\frac{\operatorname{Im}\zeta(f_0)}{\kappa}.
\label{eq:app_local_general_shift_width}
\end{equation}
These two quantities need not be equal. All results in this appendix are
local first-order approximations requiring \(|x-x_0|\ll1\) and slowly
varying \(\zeta\) and \(j_1(x)\) over the resonance interval.
Away from that interval, the unexpanded response in
Eq.~\eqref{eq:Rb_regular_thick} must be used.
In particular, the inter-resonance points \(j_1(k_0b)=0\), at which the
thick-shell expression gives \(\mathcal R_{b,\mathrm{reg}}\simeq1\), are
outside the scope of the local expansion about \(D(x_0)=0\).

\begin{acknowledgments}
 This work is supported by China National Natural Science Foundation
under contract No. 12375078, 12335002, 12675138.
This work is also supported by “the Fundamental Research Funds for the Central Universities”.
\end{acknowledgments}
\clearpage

\bibliographystyle{unsrt}

\bibliography{references-ad-modified}

\end{document}